\documentclass{article}
\PassOptionsToPackage{authoryear,round}{natbib}
\usepackage[preprint]{neurips_2026}
\usepackage{iftex}
\RequireXeTeX
\usepackage{fontspec}
\IfFontExistsTF{texgyretermes-regular.otf}{%
\setmainfont{texgyretermes}[Extension=.otf, UprightFont=*-regular,
  BoldFont=*-bold, ItalicFont=*-italic, BoldItalicFont=*-bolditalic, Ligatures=TeXOff]
}{%
\setmainfont{TeXGyreTermesX}[Extension=.otf, UprightFont=*-Regular,
  BoldFont=*-Bold, ItalicFont=*-Italic, BoldItalicFont=*-BoldItalic, Ligatures=TeXOff]
}
\IfFontExistsTF{Noto Serif CJK SC}{%
  \newfontfamily\ReportHanFont{Noto Serif CJK SC}
}{%
  \newfontfamily\ReportHanFont{FandolSong-Regular.otf}[BoldFont=FandolSong-Bold.otf]
}
\IfFontExistsTF{Noto Sans Mono CJK SC}{%
  \newfontfamily\ReportCodeFont{Noto Sans Mono CJK SC}
}{%
  \IfFileExists{assets/fonts/XingAudioMonoCJK-Regular.otf}{%
    \newfontfamily\ReportCodeFont{XingAudioMonoCJK-Regular.otf}[Path=assets/fonts/,%
      BoldFont=XingAudioMonoCJK-Regular.otf,%
      ItalicFont=XingAudioMonoCJK-Regular.otf,%
      BoldItalicFont=XingAudioMonoCJK-Regular.otf]%
  }{%
    \newfontfamily\ReportCodeFont{FandolFang-Regular.otf}
  }%
}
\newcommand{\ReportHan}[1]{{\ReportHanFont\XeTeXlinebreaklocale "zh"\relax #1}}

\usepackage{amsmath,amsfonts}
\usepackage{graphicx}
\usepackage{booktabs,array,multirow,longtable}
\usepackage{caption}
\usepackage{subcaption}
\DeclareCaptionLabelFormat{pipelinepanel}{Figure~\thefigure(#2)}
\usepackage{placeins}
\usepackage{needspace}
\usepackage{float,flafter}
\makeatletter
\let\ftype@table\ftype@figure
\makeatother
\usepackage{fvextra}
\usepackage{xurl}
\usepackage[hidelinks,unicode]{hyperref}
\usepackage{accsupp}
\newlength{\ReportTableWidth}
\newcolumntype{L}[1]{>{\raggedright\arraybackslash\hspace{0pt}}p{#1}}
\newcolumntype{C}[1]{>{\centering\arraybackslash\hspace{0pt}}p{#1}}

\newcommand{\ReportIcon}[2]{%
  \BeginAccSupp{method=hex,unicode,ActualText=#1}%
  \raisebox{-.1ex}{\includegraphics[height=1.35ex]{assets/#2.png}}%
  \EndAccSupp{}%
}
\newcommand{\ReportCheck}{\ReportIcon{2705}{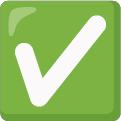}}
\newcommand{\ReportCross}{\ReportIcon{274C}{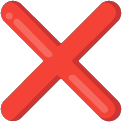}}

\title{Xing-Audio Technical Report\\[3pt]{\large Building Open Speech Intelligence for Real-World Applications}}
\author{Xing-Audio Team, Xingchen AGI Lab, China Telecom}
\hypersetup{pdftitle={Xing-Audio Technical Report},pdfauthor={Xing-Audio Team}}

\begin{document}
\maketitle
\setlength{\textfloatsep}{12pt plus 2pt minus 2pt}
\setlength{\floatsep}{8pt plus 2pt minus 2pt}
\setlength{\intextsep}{8pt plus 2pt minus 2pt}
\renewcommand{\topfraction}{.95}
\renewcommand{\bottomfraction}{.85}
\renewcommand{\textfraction}{.05}
\setcounter{topnumber}{4}
\setcounter{bottomnumber}{4}
\setcounter{totalnumber}{6}

\begingroup
\renewenvironment{quote}{\list{}{\leftmargin=12pt\rightmargin=12pt}\item\relax}{\endlist}
\begin{abstract}
We present \textbf{Xing-Audio}, an open speech technology stack for real-world speech understanding and generation, bringing together scalable data infrastructure, large-scale speech resources, specialized models, evaluation frameworks, and ASR and TTS services. At its foundation is an open-source distributed pipeline that has produced 1.965 million hours of structured speech resources across Mandarin, English, and 10 Chinese dialect groups. Our specialized models extend speech processing beyond conventional transcription to multidialect recognition, nonverbal vocalization recognition, speech restoration, and target speaker extraction. DialectASR achieves the lowest average character error rates among evaluated models on two public multidialect benchmarks, and NVVASR consistently outperforms all evaluated comparison models across four benchmarks. To assess capabilities beyond recognition accuracy, we develop Xing-Audio-InteractionEval for spoken interaction, Xing-Audio-GSREval for speech-grounded generative recognition, and Xing-Audio-TTSJudge for fine-grained speech preference evaluation. TTSJudge achieves a Pearson correlation of 0.96 with human-annotated system win rates. The stack further includes application-oriented ASR and TTS services supporting contextual understanding, structured outputs, and controllable speech generation. By developing reusable tools, data resources, models, and evaluation methods, Xing-Audio aims to lower the barriers to speech research and application development.
\end{abstract}
\endgroup

\section{Introduction}\label{sec:introduction}

Advances in large language models and generative modeling are expanding speech technology beyond recognition and synthesis toward contextual understanding and expressive interaction~\citep{qwen3omni2025}. Everyday speech varies across dialects, speakers, acoustic conditions, and contexts, and carries information beyond words.

Addressing this diversity requires more than advances in model architecture. Large-scale speech modeling depends on diverse, well-annotated data, efficient processing, and reliable evaluation. Uneven dialect resource coverage and mixed Mandarin–dialect speech pose additional challenges for Chinese speech. Conventional metrics capture only part of the capabilities needed for spoken interaction and expressive generation.

To address these needs, we develop Xing-Audio as an open speech technology stack with four contributions:

\begin{itemize}
\item \textbf{Open Tools.} A modular, distributed data pipeline with adaptive audio processing, multitask annotation, quality assessment, and scalable parallel execution.
\item \textbf{Open Data.} Large-scale Mandarin, English, and Chinese dialect resources with traceable source references and structured annotations for downstream tasks.
\item \textbf{Open Evaluation.} Evaluation frameworks for spoken interaction, generative speech recognition, and fine-grained speech preferences.
\item \textbf{Open Capabilities.} Reusable models for speech recognition, paralinguistic annotation, restoration, target speaker extraction, and preference assessment.
\end{itemize}

\section{Xing-Audio Overview}\label{sec:xing-audio-overview}

\begin{figure}[!htbp]
\centering
\includegraphics[width=\linewidth,height=.38\textheight,keepaspectratio]{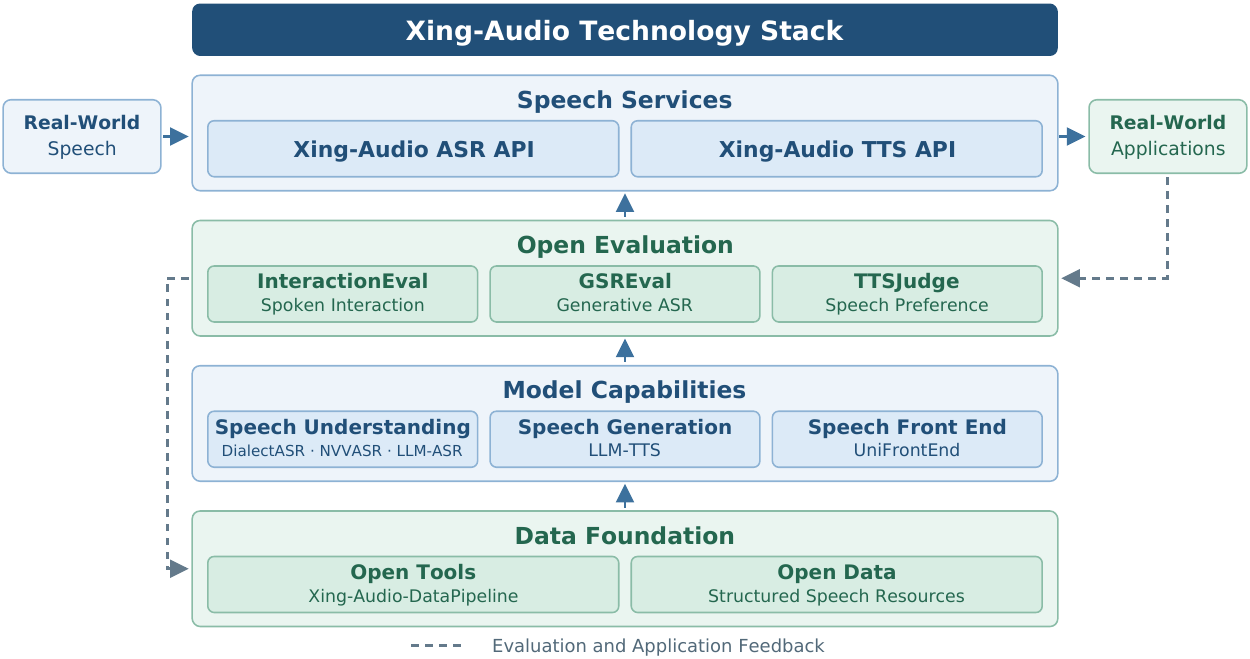}
\caption{Xing-Audio technology stack. Solid arrows show conceptual relationships between layers; dashed arrows indicate intended evaluation and application feedback.}\label{fig:01}
\end{figure}

Figure~\ref{fig:01} illustrates the organization of the Xing-Audio technology stack. The data pipeline integrates specialized annotation models, including DialectASR and NVVASR, to produce structured speech resources. Evaluation frameworks provide complementary assessments of speech capabilities, while ASR and TTS services expose selected capabilities through application-oriented interfaces.

Table~\ref{tab:overview-results} provides a summary of Xing-Audio components and capabilities, with references to the corresponding sections for further technical details.

\begin{table}[!htbp]
\centering
\caption{Summary of Xing-Audio components and capabilities.}\label{tab:overview-results}
\small
\setlength{\tabcolsep}{4pt}
\setlength{\ReportTableWidth}{\dimexpr\linewidth-2\tabcolsep\relax}
\renewcommand{\arraystretch}{1.23}
\begin{tabular}{@{}L{.25\ReportTableWidth}L{.75\ReportTableWidth}@{}}
\toprule
\textbf{Component} & \textbf{Technical highlights} \\
\midrule
DataPipeline (\S\ref{sec:production-capabilities}) & Million-hour-scale speech data production enabled by distributed execution, multi-level parallelism, task-level fault recovery, and modular processing. \\
Open Data (\S\ref{sec:dataset-overview-coverage}) & 1.965M hours of processed speech; Mandarin, English, and 10 Chinese dialect groups. Source references and structured outputs. \\
InteractionEval (\S\ref{sec:televal}) & Over 40,000 samples; 12 evaluated speech language models; Spearman correlation above 0.77 between LLM and human judgments. \\
GSREval (\S\ref{sec:gsreval}) & Four-level generative ASR evaluation, including contextual transcription, reformulation, structuring, and hallucination robustness. \\
DialectASR / LID (\S\ref{sec:dialectasr}) & 24.85\% and 12.52\% CER on GigaSpeechBench and WenetSpeech dialect benchmarks; 84.92\% LID accuracy on the ChinaVoices Challenge 2026 validation set. \\
NVVASR (\S\ref{sec:nvvasr}) & Mean composite score 64.46 on four benchmarks, 6.03 points above the strongest evaluated comparison model. \\
UniFrontEnd (\S\ref{sec:unife}) & Lower WER and higher LPS than UniSE and UniTok across seven restoration conditions; unified restoration and target speaker extraction. \\
TTSJudge (\S\ref{sec:real-judge}) & Preference accuracy of 84.43\% and 65.36\% on REAL-Eval-Standard and Fine; Pearson correlation of 0.96 with human-annotated system win rates. \\
ASR (\S\ref{sec:xing-audio-asr}) & LLM-based ASR supporting multidialect and mixed-dialect recognition across 60 Chinese dialects, speaker diarization, intelligent transcript refinement, and dialect-to-Mandarin translation. \\
TTS (\S\ref{sec:xing-audio-tts}) & LLM-based TTS supporting expressive speech generation, emotion and paralinguistic control, rapid voice cloning, and bidirectional streaming. \\
\bottomrule
\end{tabular}
\end{table}
\FloatBarrier
\clearpage

\FloatBarrier

\begingroup
\setlength{\parskip}{3pt}
\section{Open Tools · Data Pipeline}\label{sec:open-tools-data-pipeline}

\fontsize{9.5pt}{10.5pt}\selectfont
Xing-Audio-DataPipeline\footnote{\url{https://github.com/XingChen-AGI/Xing-Audio-DataPipeline}} is an open-source, distributed pipeline for million-hour-scale speech data production. It converts diverse raw recordings into speaker-aware speech segments with linguistic, paralinguistic, and acoustic quality annotations, combining existing open-source tools (Table~\ref{tab:a1}) with specialized Xing-Audio models. The repository provides implementation, configuration, and deployment documentation. Here, we focus on the key processing methods and engineering design.

\subsection{Key Challenges}\label{sec:key-challenges}

Large-scale speech data production presents four key challenges: preserving utterance integrity and speaker consistency across long recordings; annotating dialectal and paralinguistic variation under diverse acoustic conditions; assessing heterogeneous audio and transcription quality; and scaling multistage inference while maintaining reliable and extensible execution.

\subsection{Pipeline Workflow}\label{sec:pipeline-workflow}

Figure~\ref{fig:02}(\subref{fig:data-pipeline-workflow}) illustrates the processing workflow. We highlight three aspects of the design.

\textbf{Adaptive Audio Processing.} After audio standardization and vocal extraction, long recordings are segmented by speaker. Chunk-level speaker labeling is combined with incremental Hungarian matching to maintain consistent speaker identities across chunks. A two-stage merging process considers speaker identity, pause distribution, and target duration to preserve utterance continuity while balancing segment lengths. Speech onset and offset boundaries are further refined using short-time energy.

\textbf{Multitask Annotation.} Two specialized models extend annotation beyond conventional speech transcription. \textbf{Xing-Audio-DialectASR} jointly outputs dialect labels, transcripts, and timestamps within a unified inference pipeline, covering 10 dialect and accent categories. \textbf{Xing-Audio-NVVASR} jointly transcribes speech and identifies six types of paralinguistic events with their positions relative to the transcript~\citep{nvvasr2026}. The two models are described in Sections~\ref{sec:dialectasr} and~\ref{sec:nvvasr}, respectively. Character-level audio--text alignment and pause statistics further guide punctuation correction to reflect speech pauses.

\textbf{Quantitative Quality Control.} Rather than imposing a single filtering criterion for all downstream tasks, the pipeline associates each speech segment with multidimensional quality scores. DNSMOS, SNR, PESQ, STOI, and SI-SDR~\citep{dnsmos2021,pesq2001,stoi2011,sisdr2019} characterize acoustic quality, while agreement between two ASR systems serves as a proxy for transcription reliability. These scores are stored alongside linguistic, speaker, and paralinguistic annotations as searchable metadata, enabling task-specific data curation without repeated annotation.

\begin{figure}[H]
\centering
\begin{subfigure}{\linewidth}
\centering
\includegraphics[width=\linewidth,height=.32\textheight,keepaspectratio]{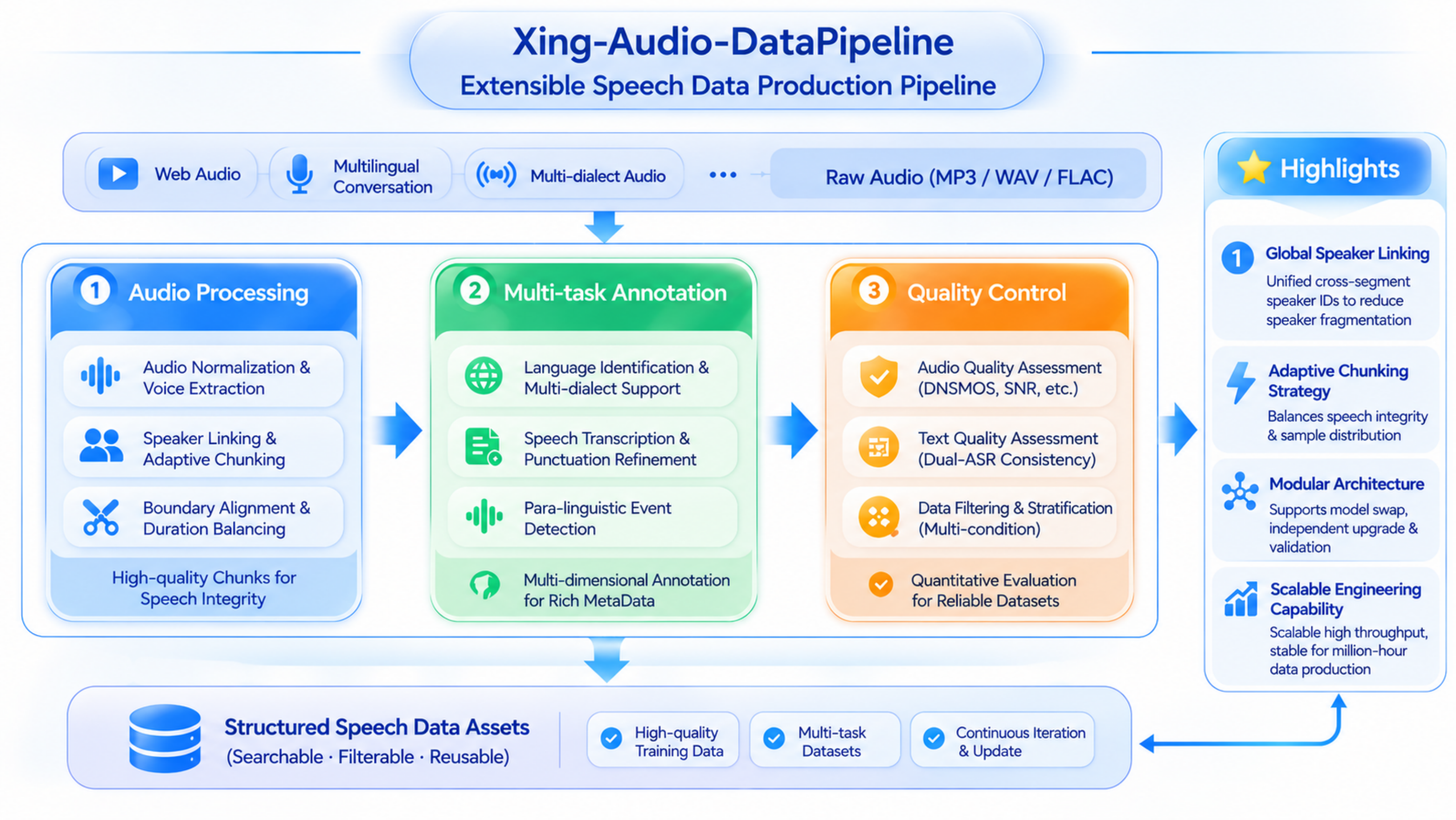}
\caption{Xing-Audio-DataPipeline workflow: raw audio processing, structured speech annotation, and quantitative quality assessment.}\label{fig:data-pipeline-workflow}
\end{subfigure}
\phantomcaption\label{fig:02}
\end{figure}

\clearpage
\endgroup
\subsection{Scalable Architecture and Production Capabilities}\label{sec:data-pipeline-architecture}\label{sec:production-capabilities}

\textbf{Reliable and Extensible Execution.} Centralized task management is decoupled from distributed computation (Figure~\ref{fig:02}(\subref{fig:data-pipeline-architecture})). Dataset- and stage-specific Redis queues track task states, while workers pull tasks and report outcomes. Lua-based atomic state transitions coordinate concurrent access; failed or timed-out tasks can be requeued individually. Standardized interfaces and independently configurable stage runtimes support independent module upgrades. Stage artifacts are stored separately from optional database ingestion. The pipeline has produced approximately 2 million hours of processed speech across Mandarin, English, and Chinese dialect collections (Section~\ref{sec:open-data-speech-resources}).

\begin{figure}[H]
\ContinuedFloat
\centering
\begin{subfigure}{\linewidth}
\centering
\includegraphics[width=\linewidth,height=.48\textheight,keepaspectratio]{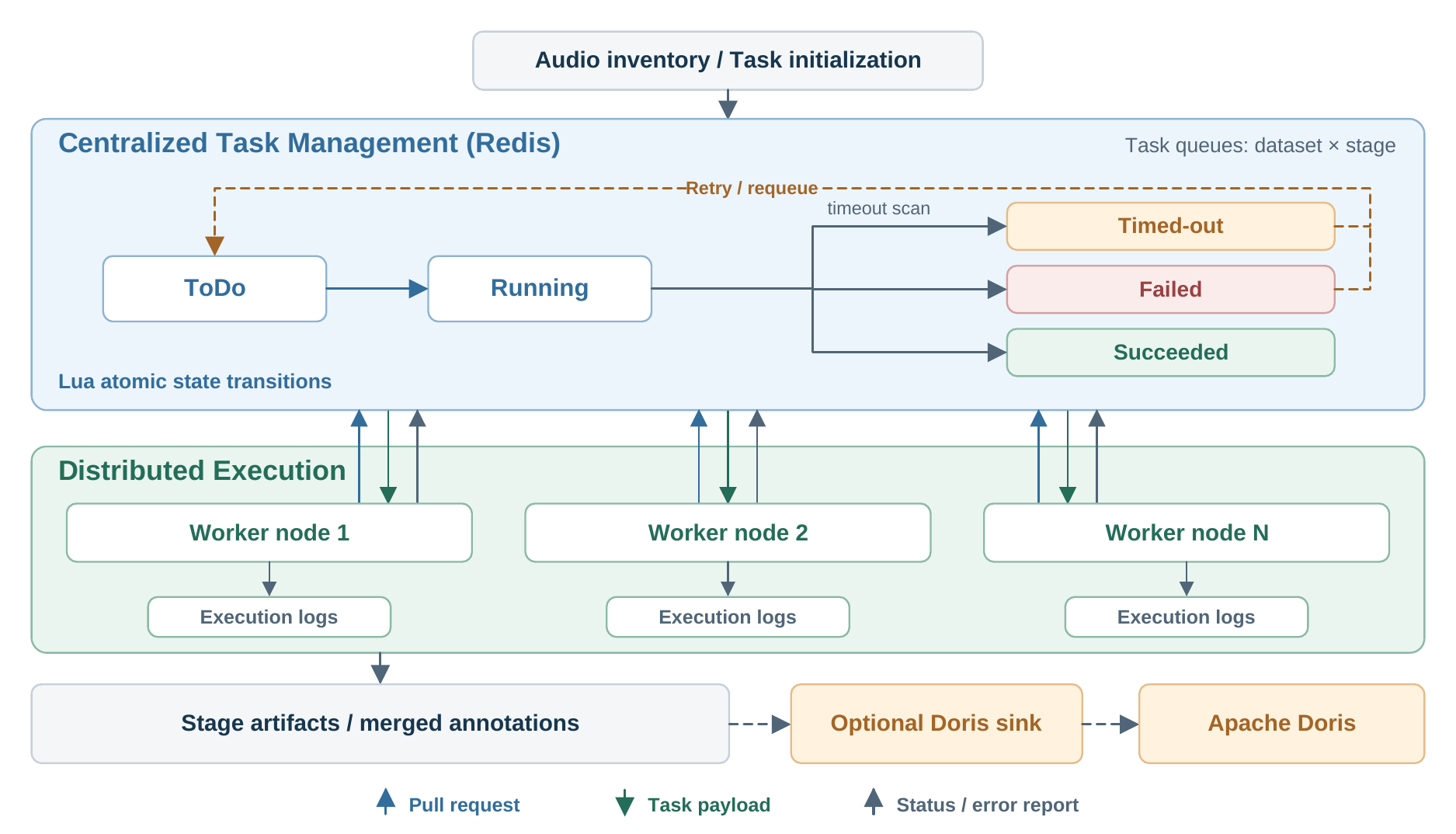}
\caption{Redis-based task management, pull-based distributed execution, task-level recovery, and optional database ingestion.}\label{fig:data-pipeline-architecture}
\end{subfigure}
\end{figure}

\textbf{Multi-level Parallelism.} Figure~\ref{fig:02}(\subref{fig:data-pipeline-parallelism}) summarizes three levels: task-level distribution across workers for horizontal scaling; stage-level concurrency between independent branches, such as linguistic and acoustic quality annotation, subject to data dependencies; and inference-level optimization using batching, vLLM, tensor parallelism, and data parallelism where supported. Relative to serial, single-sample inference, batching and parallel inference achieve approximately \textbf{$100\times$} the throughput for background music removal and ASR, and \textbf{$30\times$} for speaker segmentation. These are stage-level inference gains, not end-to-end pipeline speedups.

\begin{figure}[H]
\ContinuedFloat
\centering
\begin{subfigure}{\linewidth}
\centering
\includegraphics[width=\linewidth,height=.40\textheight,keepaspectratio]{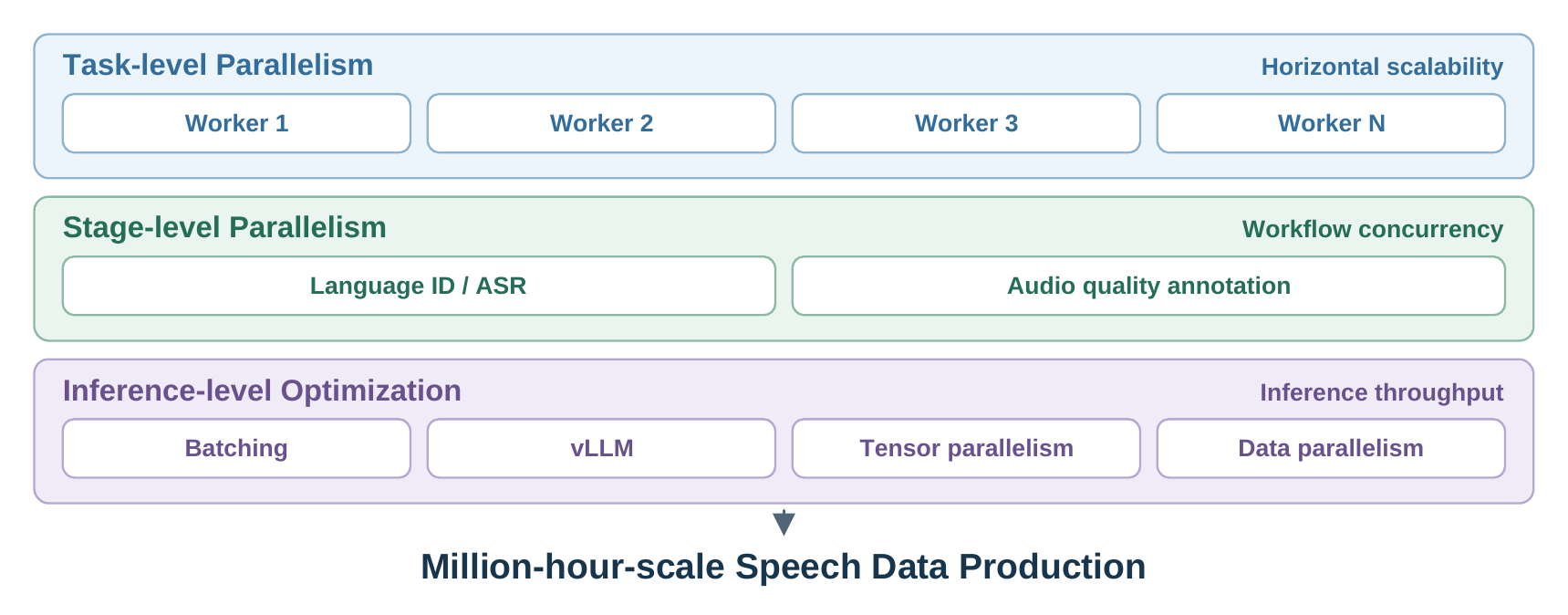}
\caption{Multi-level parallelism and stage-specific inference optimization.}\label{fig:data-pipeline-parallelism}
\end{subfigure}
\end{figure}

\FloatBarrier

\section{Open Data · Speech Resources}\label{sec:open-data-speech-resources}

\subsection{Dataset Overview \& Coverage}\label{sec:dataset-overview-coverage}

Using Xing-Audio-DataPipeline, we construct large-scale speech resources covering Mandarin, English, and 10 major Chinese dialect groups, with particular emphasis on dialects for which large public corpora remain scarce.

The dataset indexes \textbf{2.526 million hours} of raw audio in total, including \textbf{601,135 hours} of dialect speech, \textbf{1.316 million hours} of Mandarin, and \textbf{581,219 hours} of English. After speaker segmentation and filtering for single-speaker clips with silence at both ends, \textbf{1.965 million hours} of usable speech remain, including \textbf{465,192 hours} of dialect speech, \textbf{1 million hours} of Mandarin, and \textbf{500,000 hours} of English.\footnote{Demo repository: \url{https://huggingface.co/datasets/XingChen-AGI/Xing-Audio-Data-ZhEn}}\footnote{Demo repository: \url{https://huggingface.co/datasets/XingChen-AGI/Xing-Audio-Data-Dialect}}

\begin{figure}[H]
\centering
\includegraphics[width=\linewidth,height=.55\textheight,keepaspectratio]{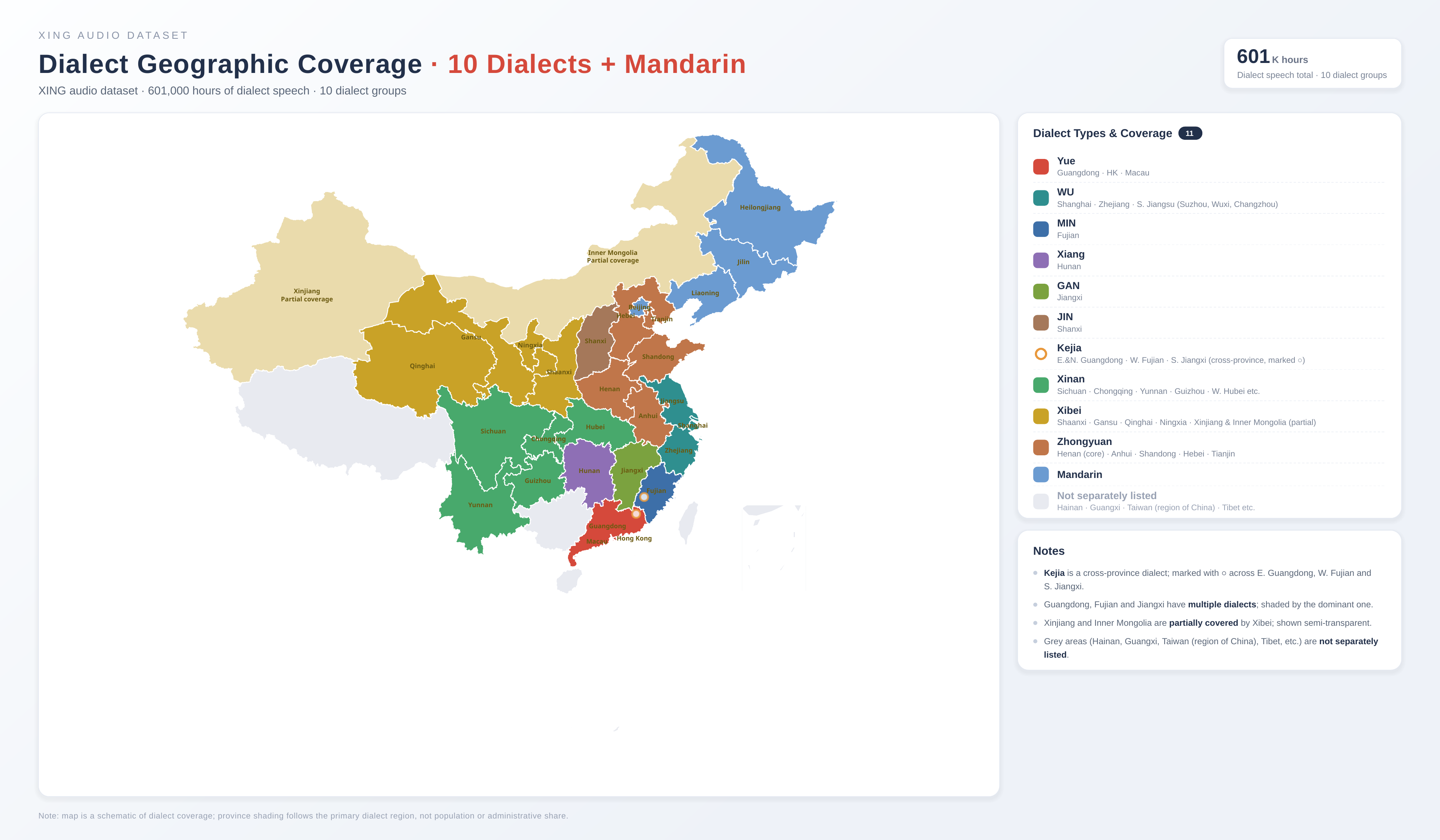}
\caption{Geographic coverage of the dialect dataset spanning 10 major Chinese dialect groups.}\label{fig:03}
\end{figure}

The dialect data span 10 major groups: \textbf{Yue (Cantonese), Wu, Min, Xiang, Gan, Jin, Hakka, Southwestern Mandarin, Northwestern Mandarin, and Central Plains Mandarin}. Mixing Mandarin and local dialects is common in spontaneous speech. The language identification (LID) model classified approximately 110,000 hours in this dialect collection as Mandarin, indicating substantial Mandarin content within the dialect collection, which may include mixed Mandarin-dialect speech. Figure~\ref{fig:03} shows geographic coverage, and Table~\ref{tab:a2} gives the duration for each dialect region.

\begin{figure}[H]
\centering
\includegraphics[width=\linewidth,height=.55\textheight,keepaspectratio]{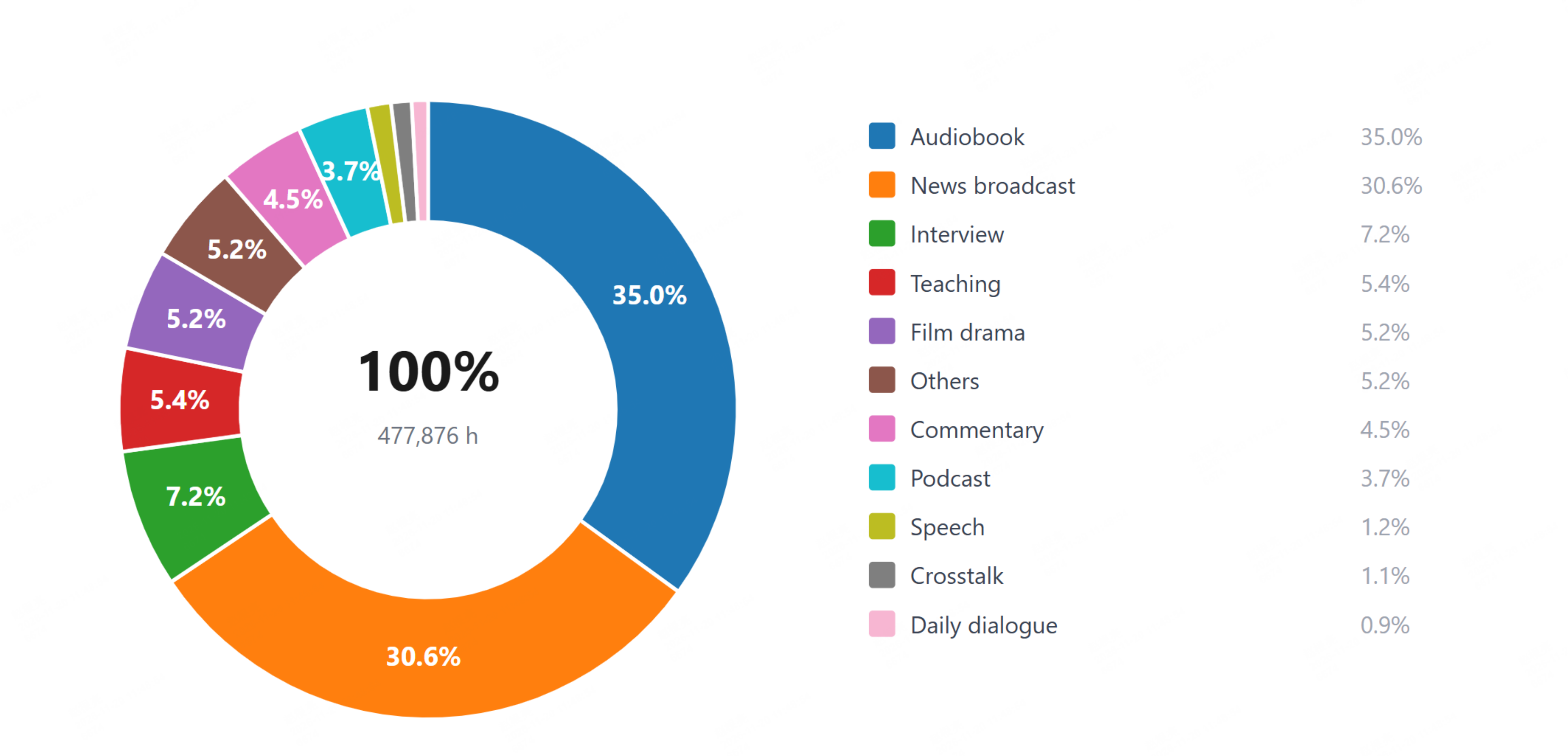}
\caption{Domain distribution of the domain-labeled Mandarin speech subset.}\label{fig:04}
\end{figure}

Furthermore, we analyzed the distribution of the \textbf{1 million hours} of Mandarin speech. Metadata was used to categorize approximately \textbf{477,880 hours} by domain across 24 real-world settings, including podcasts, interviews, film drama, and audiobooks. For the remaining \textbf{522,120 hours}, a foundation model was used to annotate speaker attributes and emotion. This includes gender, age group, and 17 emotion labels, with an average of \textbf{1.62} emotion labels per segment. Figure~\ref{fig:04} shows the distribution of the domain-labeled subset. The appendix gives the domain, speaker, and emotion distributions (Tables~\ref{tab:a3}-\ref{tab:a5}) and segment durations by language (Table~\ref{tab:a6}).

\subsection{Structured Data for Diverse Speech Tasks}\label{sec:structured-data-for-diverse-speech-tasks}

Different speech tasks require different data formats, annotations, and quality levels~\citep[see, e.g.,][]{wenetspeech2022,emilia2024}. To accommodate these requirements, we organize speech resources into traceable source references and standardized processing outputs.

\textbf{Data Deliverables.} The structured outputs include source URLs, timestamps, transcripts, speaker annotations, quality scores, and structured metadata, as summarized in Table~\ref{tab:1}. Source references and timestamps enable segment retrieval without distributing raw audio directly.

\textbf{Data Organization.} Long-form source recordings are indexed alongside segment-level annotations for 1-30 second speech clips. Speaker cluster IDs and timestamps support retrieval of individual utterances and assembly of longer speech sequences as needed.

\textbf{Data Quality and Composition.} Task-specific datasets can be constructed using custom quality thresholds and by selecting and combining speech segments according to language, dialect, domain, speaker, duration, and quality scores. This flexible organization supports diverse tasks, including speech pretraining, recognition, generation, target speaker extraction, and evaluation.

\begin{table}[H]
\centering
\caption{Overview of data deliverables. The table lists the metadata and annotations generated by the speech data pipeline.}\label{tab:1}
\small
\setlength{\tabcolsep}{3.5pt}
\setlength{\ReportTableWidth}{\dimexpr\linewidth-2\tabcolsep\relax}
\renewcommand{\arraystretch}{1.26}
\begin{tabular}{@{}L{0.2400000\ReportTableWidth}L{0.7600000\ReportTableWidth}@{}}
\toprule
Deliverable & Contents \\
\midrule
Source Information & Original audio URLs for tracing and locating source material. \\
Basic Audio Metadata & Audio name, sample rate, duration, domain, and other basic attributes. \\
Timestamp Information & Start and end times for speaker segments within the source audio, usable leading and trailing silence, and long internal silences for precise retrieval, extraction, and further segmentation. \\
Speaker Information & Speaker cluster IDs and language IDs. Speaker cluster IDs distinguish speakers without linking to real identities and are generated independently for each corpus. \\
Transcription and Alignment & Transcripts from several state-of-the-art ASR models, with punctuation refined using silence between characters. \\
Quality Assessment & Audio quality includes SNR, DNSMOS, PESQ, STOI, SI-SDR, and bandwidth flags. Text quality is represented by ASR transcription confidence. \\
Dataset Statistics & Duration by language and distributions for metrics including transcription confidence, SNR, and DNSMOS. Some datasets also report distributions by domain, age group, and gender. \\
\bottomrule
\end{tabular}
\end{table}

\clearpage
\subsection{Licensing, Privacy, and Rights}\label{sec:licensing-privacy-and-rights}

Table~\ref{tab:2} lists the licensing terms applicable to the respective resources when made available. Users must provide the attribution each applicable license requires and identify any changes to processed outputs. Original source materials remain subject to their own licenses and attribution requirements.

\begin{table}[!htbp]
\centering
\caption{Licensing terms for Xing-Audio resources.}\label{tab:2}
\small
\setlength{\tabcolsep}{3.5pt}
\setlength{\ReportTableWidth}{\dimexpr\linewidth-4\tabcolsep\relax}
\renewcommand{\arraystretch}{1.16}
\begin{tabular}{@{}L{0.3400000\ReportTableWidth}L{0.1700000\ReportTableWidth}L{0.4900000\ReportTableWidth}@{}}
\toprule
Resource & License & Key Terms \\
\midrule
Source URL list & CC BY-NC 4.0 & Applies only to the index list itself for noncommercial use; no rights to source audio are granted. \\
Structured outputs (transcripts, annotations, and quality metadata) & CC BY 4.0 & Commercial use permitted; the license covers only structured outputs from this dataset and excludes raw audio. \\
Core pipeline code & Apache License 2.0, commercially available under conditions. & Core code is open-source. For end-to-end commercial use, users shall replace noncommercial third-party modules with the supplied commercial alternatives and bear corresponding liabilities. \\
\bottomrule
\end{tabular}
\end{table}
\FloatBarrier

\subsection{Future Development}\label{sec:release-roadmap-community-impact}

We will continue to upgrade Xing-Audio-DataPipeline and expand the corresponding speech resources. Future development will focus on broader Chinese dialect coverage, long-form single-speaker speech, and two-speaker dialogues, together with richer structured attribute annotations at both the utterance and dialogue levels. These extensions will support speech understanding and generation across longer temporal contexts and more diverse interaction scenarios. If you use the pipeline or released data in your research, please cite this report and acknowledge each resource as its license requires.

Demo samples will be made available first through the two dataset repositories linked in Section~\ref{sec:dataset-overview-coverage}, with a full release planned for the future.

\FloatBarrier

\section{Open Evaluation · Benchmarks}\label{sec:open-evaluation-benchmarks}

Xing-Audio develops two task-oriented benchmarks that extend speech evaluation beyond conventional recognition accuracy: InteractionEval for spoken interaction and GSREval for grounded generative speech recognition. The learned speech evaluator TTSJudge is presented separately in Section~\ref{sec:real-judge}.

\subsection{InteractionEval}\label{sec:televal}

InteractionEval~\citep{televal2026}\footnote{\url{https://github.com/XingChen-AGI/Xing-Audio-InteractionEval}} is a two-tier benchmark for real-world spoken interaction in Chinese. It extends evaluation beyond semantic correctness and reveals gaps between acoustic perception, user state understanding, and natural interactive responses.

Real-world spoken interaction presents several challenges~\citep[see also][]{voicebench}:
\begin{itemize}
\setlength{\itemsep}{0pt}\setlength{\parsep}{0pt}\setlength{\topsep}{2pt}
\item \textbf{Complex acoustic environments.} Noise, reverberation, multiple speakers, and far-field input can make perception unreliable.
\item \textbf{Dialectal and colloquial variation.} Regional dialects, nonstandard pronunciation, and colloquial expressions make semantic understanding harder.
\item \textbf{Paralinguistic cues.} Models struggle to consistently perceive and use implicit information such as emotion, age, coughing, and laughter.
\item \textbf{Adaptive interaction.} Models must adapt how they respond to the user's state and the dialogue context, even when a semantically correct answer is available.
\end{itemize}
\pagebreak[4]

\begingroup
\setlength{\parskip}{8pt}
\setlength{\baselineskip}{12pt}
To address these challenges, we built \textbf{InteractionEval}, a large-scale instruction-free benchmark of over 40,000 samples spanning five Chinese dialects and 11 acoustic conditions, with a mix of real recordings and high-quality synthesized speech. As Figure~\ref{fig:05} illustrates, the evaluation contains two tiers.

\textbf{Reliable Content Fulfillment} measures correct task comprehension and completion across knowledge QA, dialect understanding, everyday public policy, multi-turn dialogue, scene understanding and acoustic robustness.

\textbf{Interactional Appropriateness} assesses contextually appropriate responses informed by implicit acoustic cues, including safety and ethics, natural small talk, empathetic replies, dialect and age adaptation, and responses to non-speech sounds.

\begin{figure}[!htbp]
\centering
\includegraphics[width=\linewidth,height=.55\textheight,keepaspectratio]{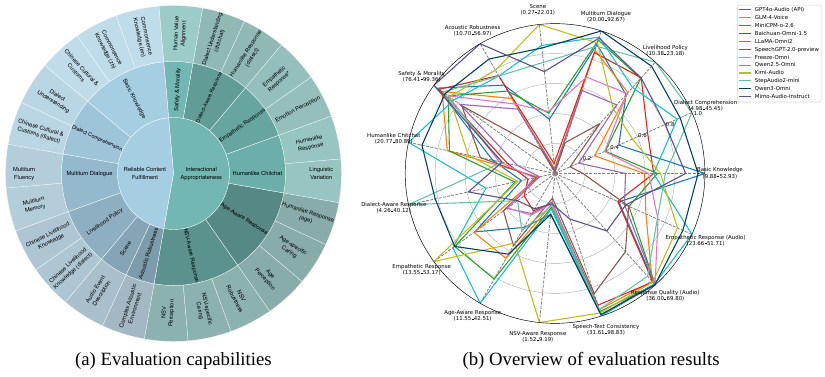}
\caption{InteractionEval Overview. (a) Evaluation capabilities across aspects and tasks. (b) Radar values are normalized by the best score on each metric; parentheses show the observed score range.}\label{fig:05}
\end{figure}

Based on these tiers, InteractionEval uses \textbf{FAQA} (factual audio question answering) and \textbf{OEAC} (open-ended audio conversation) tasks. The assessment combines string matching, LLM-as-a-judge evaluation~\citep{llmjudge2023}, DNSMOS, WER/CER, and an external emotion classifier to evaluate text content, speech quality, and interaction behavior. We evaluated \textbf{12 leading speech language models} and observed the following key findings:
\begin{itemize}
\setlength{\itemsep}{7pt}\setlength{\topsep}{5pt}\setlength{\parsep}{0pt}
\item Models performed well on knowledge understanding and safety but showed marked declines in natural small talk, empathetic responses, and situational adaptation. Qwen3-Omni exhibited relatively balanced performance overall.
\item Noise, reverberation, and dialect input substantially reduced performance, especially for varieties like Cantonese and Shanghainese that differ substantially from Standard Mandarin.
\item Models could recognize emotions and nonspeech sounds but often struggled to respond appropriately. We term this the \textit{Caption Trap}: models tend to describe what they hear while overlooking how it should inform their response, a failure that content-only evaluation may miss.
\item Appropriate text responses did not consistently yield natural speech, with some models producing text-audio inconsistencies, limited emotional expression, or flat prosody.
\end{itemize}

LLM judgments correlate strongly with human ratings, with a Spearman correlation coefficient above 0.77, supporting automated evaluation of open-ended spoken interactions.\par
\newpage
\endgroup
\subsection{GSREval}\label{sec:gsreval}

Conventional speech recognition focuses on recovering spoken content, whereas applications such as meeting transcription, dialect translation, and structured information extraction require additional semantic processing. Although generative speech models extend these capabilities, they also introduce risks of unsupported generation, acoustic hallucination, and instruction drift~\citep[on ASR hallucinations, see][]{carelesswhisper2024}.

To address these challenges, \textbf{GSREval}~\citep{gsreval2026} introduces \textbf{Grounded Generative Speech Recognition (GSR)}, which formulates speech recognition as generative text reconstruction constrained by evidence in the input speech. The framework defines four levels of reformulation: literal transcription, canonical reformulation, semantic reformulation, and speech-grounded structuring.

\begin{figure}[H]
\centering
\includegraphics[width=\linewidth,height=.55\textheight,keepaspectratio]{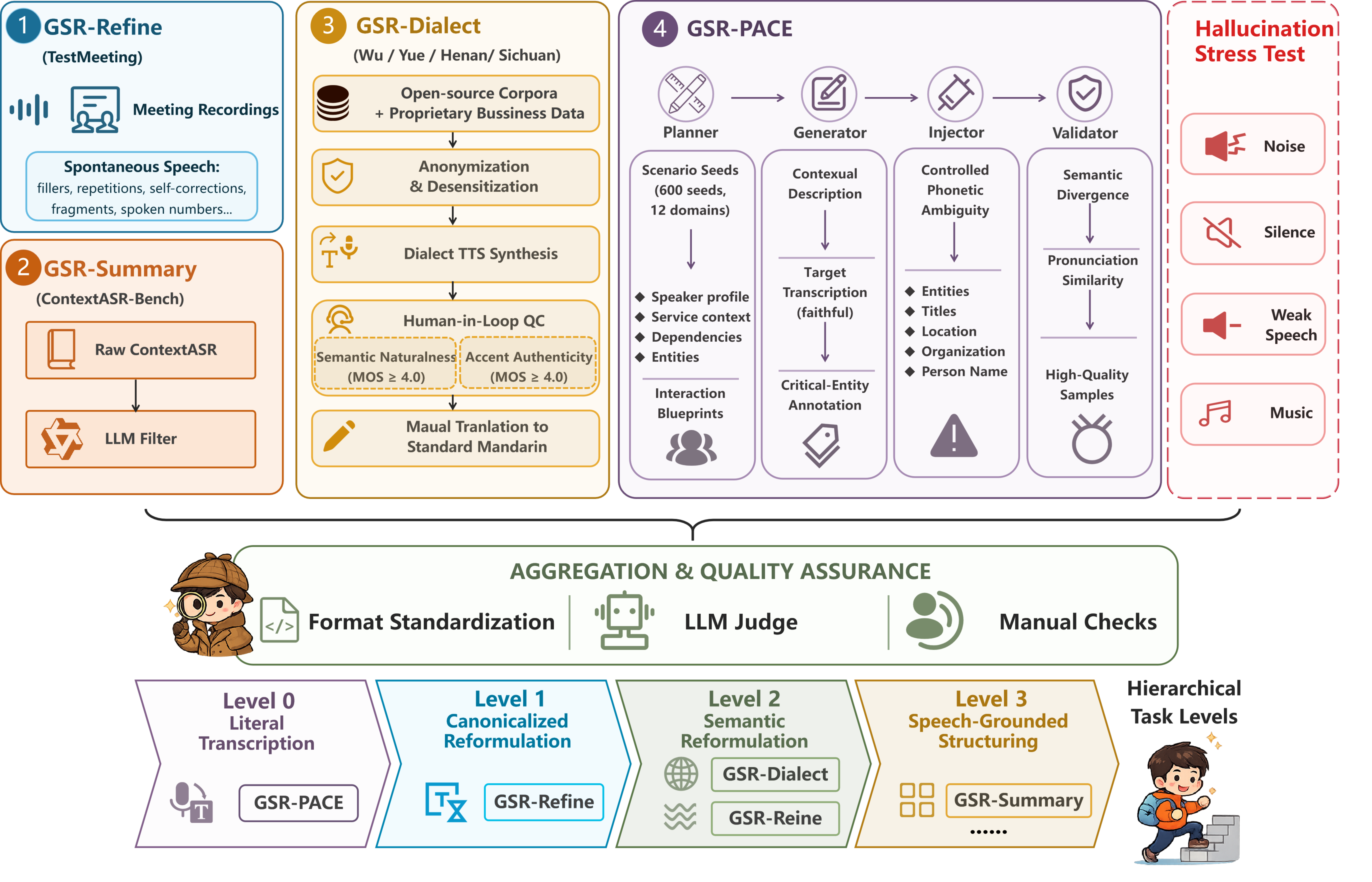}
\caption{Overview of GSREval: Data Construction, Quality Assurance, and Hierarchical Task Organization.}\label{fig:06}
\end{figure}

As Figure~\ref{fig:06} shows, \textbf{GSREval}\footnote{\url{https://github.com/XingChen-AGI/Xing-Audio-GSREval}} is designed to cover faithful transcription with context, concise meeting transcription, dialect translation, structured information generation, and hallucination stress tests. Its evaluation combines objective metrics—such as \textbf{character error rate (CER), entity error rate (EER), and contextual gain (ΔCER)}—with LLM-as-a-judge semantic evaluation, \textbf{hallucination trigger rate (HTR), and average hallucination length (AHL)}. Human preference judgments are also used to validate the automated evaluation.

We evaluated architectures ranging from conventional ASR to end-to-end speech LLMs. Transcription-oriented models achieved higher literal recognition accuracy but performed less well on higher-level reformulation. Conversely, generative models produced more readable text and performed better on complex reformulation tasks, albeit with risks of acoustic hallucination, unsupported generation, and instruction drift. The study also identified a metric paradox in concise meeting transcription: text normalization and semantic refinement can move the output away from the literal transcript, making CER a poor proxy for actual text quality. These results reveal the inherent trade-offs among transcription fidelity, semantic reformulation, and reliable grounding in speech.

\FloatBarrier

\pagebreak[4]
\section{Open Capabilities · Speech Models}\label{sec:open-capabilities-speech-models}

This section presents four reusable speech models. DialectASR and NVVASR provide recognition and annotation capabilities for the data pipeline (Section~\ref{sec:open-tools-data-pipeline}), while UniFrontEnd and TTSJudge address speech front-end processing and learned speech evaluation, respectively.

\subsection{DialectASR}\label{sec:dialectasr}

\textbf{DialectASR}\footnote{\url{https://huggingface.co/XingChen-AGI/Xing-Audio-DialectASR}} provides end-to-end speech recognition across 10 dialect categories alongside standalone dialect classification. It jointly outputs dialect labels, transcripts, punctuation, and timestamps. We release model weights and inference code.

Multidialect speech recognition is complicated by variations in pronunciation, tone, and vocabulary, blurred dialect boundaries, and uneven training data distributions. Conventional cascades for dialect identification, transcription, punctuation, and timestamp prediction further increase processing complexity.

To address this, we fully fine-tuned FireRedASR2-AED~\citep{fireredasr2s2026} to build the end-to-end Xing-Audio-DialectASR model. Special dialect tokens unify dialect classification and punctuated transcription in sequence-to-sequence (Seq2Seq) decoding, while a CTC branch predicts segment timestamps, enabling joint prediction within a unified inference pipeline. We also developed the standalone Xing-Audio-DialectLID model on FireRedLID~\citep{fireredasr2s2026}, extending classification to 10 dialect and accent categories. Class-balanced augmentation using our own corpora improves recognition for low-resource categories. The model was trained on nearly \textbf{465,000 hours} of Xing-Audio-Data-Dialect speech.

\textbf{Performance and Analysis.} As shown in Table~\ref{tab:3}, DialectASR achieves average CERs of 24.85\% and 12.52\% on the public GigaSpeechBench and WenetSpeech dialect benchmarks~\citep{gigaspeechbench2026,wenetspeechchuan2025,wenetspeechyue2025,wenetspeechwu2026}, respectively. These are the lowest among the evaluated models and represent relative reductions of 2.9\% and 8.5\% from the base model. On the KeSpeech Mandarin benchmark~\citep{kespeech2021}, its CER of 3.70\% is close to the base model's 3.62\%, indicating that multidialect enhancement largely preserves Mandarin recognition. Agreement between dialect labels and transcriptions reaches 96.73\% on the WenetSpeech test set. 

For dialect identification, Table~\ref{tab:4} shows that the standalone DialectLID model achieves 84.92\% average accuracy on the ChinaVoices Challenge 2026 validation set~\citep{liao2026summary} across 10 dialect categories, and 81.76\% mean accuracy across the four reported benchmarks. Performance remains sensitive to regional data distributions and within-dialect variation; for example, a regional distribution mismatch limits accuracy on the GigaSpeechBench Gan subset.

\begin{table}[!htbp]
\centering
\caption{Multidialect ASR results (CER, \%).}\label{tab:3}
\small
\setlength{\tabcolsep}{3.5pt}
\setlength{\ReportTableWidth}{\dimexpr\linewidth-6\tabcolsep\relax}
\renewcommand{\arraystretch}{1.16}
\begin{tabular}{@{}L{0.3700000\ReportTableWidth}C{0.2200000\ReportTableWidth}C{0.2100000\ReportTableWidth}C{0.2000000\ReportTableWidth}@{}}
\toprule
\textbf{Models} & \textbf{GigaSpeechBench} & \textbf{WenetSpeech} & \textbf{KeSpeech} \\
\midrule
Qwen3-ASR-1.7B~\citep{shi2026qwen3asr} & 31.74 & 18.18 & 5.17 \\
FunASR-Realtime & 25.92 & 16.20 & 5.02 \\
Qwen3.5-Omni-Plus & 28.66 & 16.34 & 3.12 \\
FiredASR2S-AED & 25.60 & 13.68 & 3.62 \\
\textbf{Xing-Audio-DialectASR} & 24.85 & 12.52 & 3.70 \\
\bottomrule
\end{tabular}
\end{table}

\begin{table}[!htbp]
\centering
\caption{Multidialect LID results (accuracy, \%). FireRedLID results are coarse-group predictions mapped to the 12 classes.}\label{tab:4}
\small
\setlength{\tabcolsep}{3.5pt}
\setlength{\ReportTableWidth}{\dimexpr\linewidth-8\tabcolsep\relax}
\renewcommand{\arraystretch}{1.16}
\begin{tabular}{@{}L{0.3500000\ReportTableWidth}C{0.1600000\ReportTableWidth}C{0.2000000\ReportTableWidth}C{0.1600000\ReportTableWidth}C{0.1300000\ReportTableWidth}@{}}
\toprule
\textbf{Models} & \textbf{ChinaVoices} & \textbf{GigaSpeechBench} & \textbf{WenetSpeech} & \textbf{KeSpeech} \\
\midrule
FireRedLID & 58.11 & 66.38 & 90.42 & 73.32 \\
\textbf{Xing-Audio-DialectLID} & 84.92 & 67.16 & 98.55 & 81.61 \\
\bottomrule
\end{tabular}
\end{table}

\FloatBarrier

\pagebreak[4]
\subsection{NVVASR}\label{sec:nvvasr}

\textbf{NVVASR}~\citep{nvvasr2026} jointly recognizes speech and nonverbal vocalizations (NVVs), preserving both spoken content and the positions of vocal events relative to the transcript. Its development combines end-to-end modeling with iterative refinement of paralinguistic supervision.

A laugh, a sigh, or a breath between phrases can help a listener interpret an utterance, yet conventional transcripts often omit these sounds~\citep{nvspeech2025,nvvchallenge2026}. Quiet breaths are easy to miss, breathing and sighing can be difficult to distinguish, and the frequency of occurrence varies substantially across event classes. Furthermore, even when an event is correctly identified, its class label alone does not tell the reader where it occurred relative to the spoken words.

To preserve this relationship, NVVASR takes raw audio as input and produces a transcript with inline tags for six event classes: breathing, laughter, crying, sighing, coughing, and throat clearing. Each tag identifies the class of a single event, and its placement indicates its position relative to the surrounding words, rather than acoustic onset and offset times. Tagging each occurrence separately preserves event counts and order, including repeated events of the same class. In this way, a single end-to-end model performs transcription, event recognition, and text-relative localization.

\textbf{Data Construction and Supervision.} To train the model, we used approximately 472 hours of existing weakly labeled data and an internal audio collection of approximately 500,000 hours as source material. Multistage filtering yielded approximately 2,200 hours of training data. Across five rounds of active learning and model refinement, annotators reviewed approximately 83 hours of audio.

\begin{figure}[!htbp]
\centering
\includegraphics[width=\linewidth,height=.55\textheight,keepaspectratio]{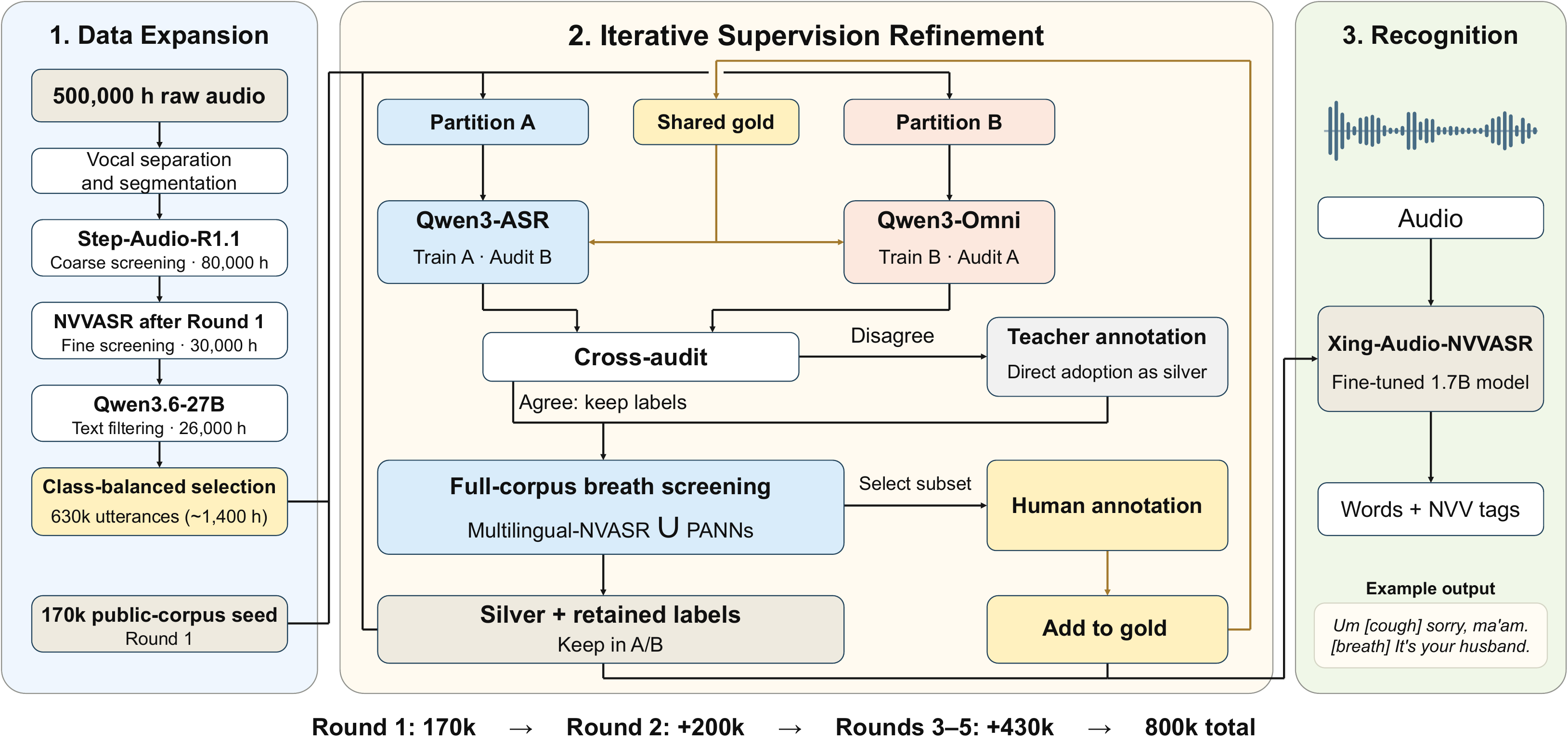}
\caption{Overview of progressive data mining and iterative supervision refinement.}\label{fig:07}
\end{figure}

As illustrated in Figure~\ref{fig:07}, we used heterogeneous models to cross-check existing transcripts and a teacher model to reannotate utterances when an auditing model disagreed with the existing labels. Because agreement could conceal a shared omission (e.g., both models missing the same quiet breath), we also screened the audio for potentially missing breaths and selected candidates for human review.

\textbf{Performance and Analysis.} We constructed four test sets from public benchmarks and real-world recordings (including podcasts) to evaluate nine models: WESR-400-Relabeled (adapted from WESR, \citealp{yang2026wesr}), NVVSpeech-500, XMLY-600, and XYZ-1800. Together, they comprise 3,306 recordings totaling approximately 8.47 hours, with 5,983 manually annotated events.

\begin{figure}[!htbp]
\centering
\includegraphics[width=\linewidth,height=.55\textheight,keepaspectratio]{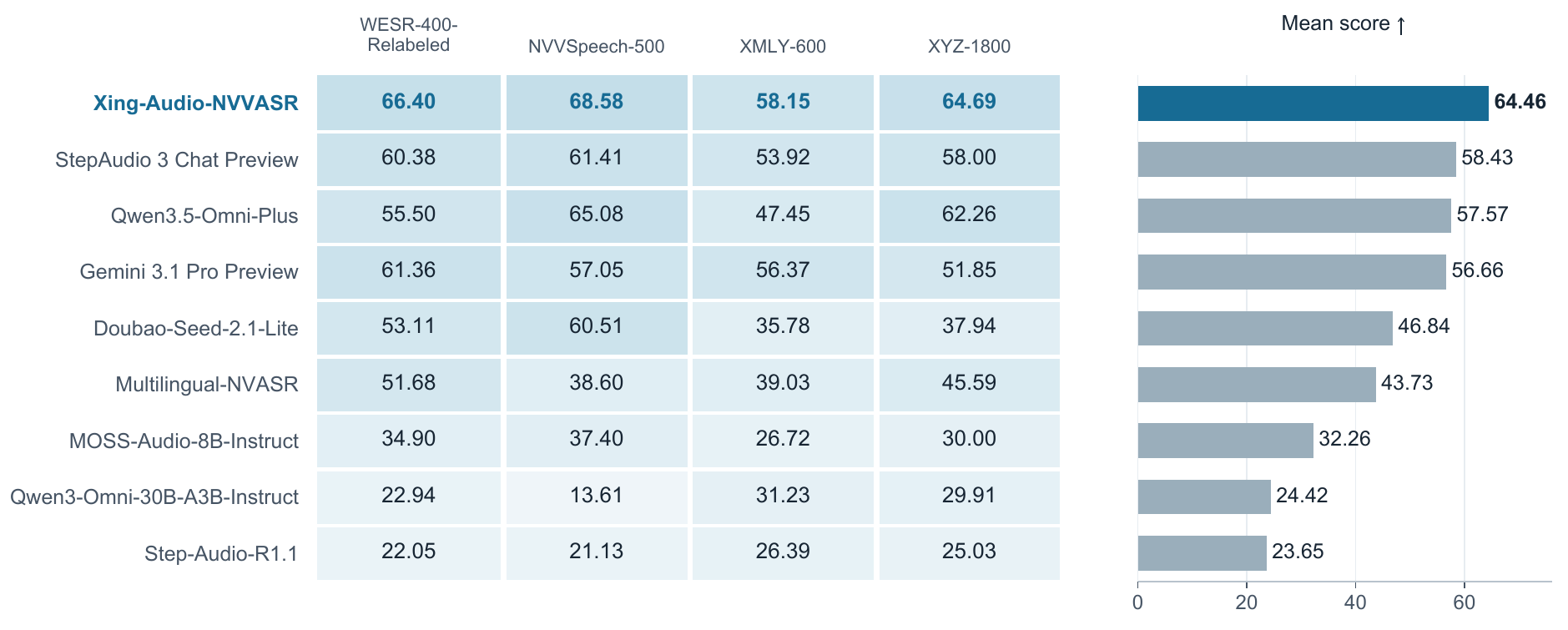}
\caption{Comparison of nonverbal vocalization (NVV) recognition methods across four benchmarks.}\label{fig:08}
\end{figure}

NVVASR\footnote{\url{https://huggingface.co/XingChen-AGI/Xing-Audio-NVVASR}} achieves the highest composite score on each of the four benchmarks (Figure~\ref{fig:08}). Averaged equally across benchmarks, its score is 64.46, compared with 58.43 for StepAudio 3 Chat Preview, the strongest comparison model on average. This difference of 6.03 points corresponds to a relative improvement of 10.32\%. The mean score is also 20.73 points above the strongest open-source baseline. Breathing-event recall exceeds the open-source baselines on all four benchmarks. NVVASR also achieves the highest six-class macro-F1 and micro-F1 and the lowest mean normalized tag distance (mNTD) on each benchmark~\citep{nvvasr2026}.

Because quiet breaths are easily omitted during annotation, we scrutinized this specific event. Compared with the annotation teacher, Qwen3.5-Omni-Plus, NVVASR achieves breathing-event F1 gains of 31.57 percentage points on WESR-400-Relabeled, 16.81 on NVVSpeech-500, 20.46 on XMLY-600, and 14.40 on XYZ-1800. These results support the use of model cross-checks and targeted human review to improve supervision, suggesting that annotation completeness and consistency remain critical as the volume of weakly labeled training data increases.

\FloatBarrier

\subsection{UniFrontEnd}\label{sec:unife}

\textbf{UniFrontEnd}~\citep{unife2026} unifies general speech restoration (GSR) and target speaker extraction (TSE) in a generative speech front end that combines acoustic and semantic cues. The unified front end can also be used for dataset preparation.

Real-world recordings can contain background noise, reverberation, competing speech, and transmission artifacts, often in combination. Conventional speech enhancement methods are typically designed for individual tasks, making combinations of degradations difficult to handle within a single system. Large audio language models (LALMs) and neural audio codecs allow both GSR and TSE to be formulated as conditional speech generation. Under severe degradation, unreliable input cues can lead a model to produce natural-sounding speech that departs from the original utterance. Reliable semantic cues help preserve what was said, while fine-grained acoustic cues help recover speech detail and speaker characteristics.

\begin{figure}[!htbp]
\centering
\includegraphics[width=.99\linewidth,height=.55\textheight,keepaspectratio]{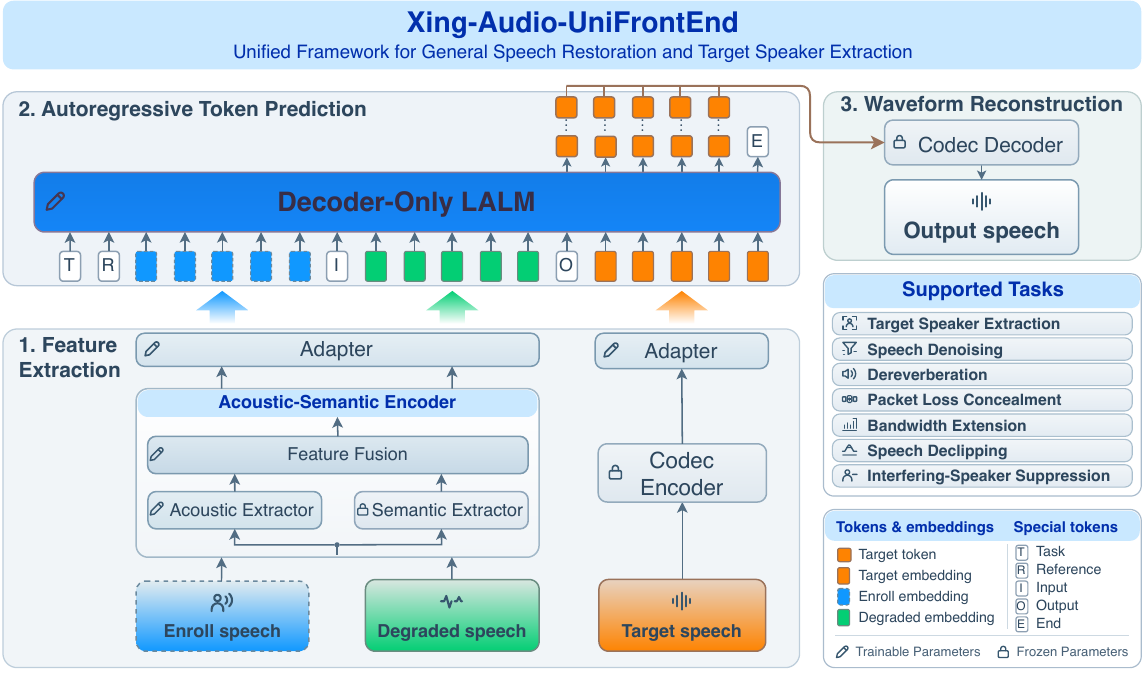}
\caption{Overall architecture of UniFrontEnd.}\label{fig:09}
\end{figure}

As shown in Figure~\ref{fig:09}, UniFrontEnd encodes the input speech in two parallel streams. The semantic stream uses pretrained WavLM~\citep{wavlm2022} to extract linguistic features. The acoustic stream captures fine-grained detail from a complex spectrogram that retains magnitude and phase information. Bidirectional cross-attention lets each stream incorporate information from the other. A Transformer-based LALM uses the fused representation and, for TSE, an encoded enrollment utterance from the target speaker to generate discrete speech tokens autoregressively. A neural audio codec decodes the tokens into a waveform.

\textbf{Performance and Analysis.} On Libri2Mix~\citep{librimix2020}, UniFrontEnd outperforms LLaSE-G1~\citep{llaseg12025}, UniSE~\citep{unise2025}, and UniTok~\citep{unitok2025} on all four denoising metrics (PESQ, STOI, SBS, and LPS). It also achieves the highest PESQ and SBS scores for TSE and the highest PESQ, SBS, and LPS scores for joint TSE and denoising.

In the GSR evaluation, UniFrontEnd achieves higher LPS and lower word error rate (WER) than UniSE and UniTok across all seven conditions. These include six individual degradations (noise, reverberation, interfering speech, bandwidth limitation, clipping, and packet loss) and a condition that combines all six, where UniFrontEnd leads by the widest margin. For degradations excluded from training, UniFrontEnd achieves the highest SBS and lowest WER under codec distortion and leads on all three reported metrics (LPS, SBS, and WER) under wind noise.

The ablation results show that the two streams play complementary roles. Removing the semantic stream primarily harms linguistic consistency, while removing the acoustic stream has a larger effect on perceptual quality and intelligibility. The results also show that bidirectional cross-attention improves restoration. In the acoustic-only ablation, complex spectral features outperform magnitude-only features, especially under combined degradation.

Detailed evaluation results are provided in the appendix of \citet{unife2026}. To support reproducibility, we release the model weights, evaluation datasets, and experimental scripts through Xing-Audio-UniFrontEnd\footnote{\url{https://github.com/XingChen-AGI/Xing-Audio-UniFrontEnd}}.

\subsection{TTSJudge}\label{sec:real-judge}

\textbf{TTSJudge}~\citep{real2026} combines pairwise speech-preference prediction with structured comparisons that link temporally referenced audio observations to affected dimensions and the overall judgment. The model is designed to provide diagnostic signals for TTS evaluation, data curation, and model development.

As basic TTS capabilities improve, evaluation increasingly focuses on humanlike details such as pauses, prosody, and emotional expression. However, most existing foundation-model evaluators return a global preference without defect location or supporting evidence. Because differences between advanced TTS systems can be subtle and human judgments are subjective, human-only evaluation is costly and difficult to scale.

\begin{figure}[!htbp]
\centering
\includegraphics[width=\linewidth,height=.55\textheight,keepaspectratio]{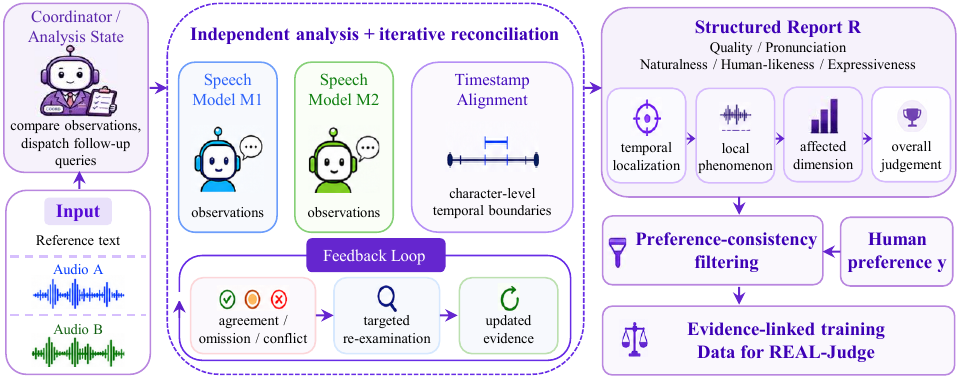}
\caption{Overview of REAL-Jury. Independent analyses and timestamp alignment are iteratively reconciled into structured reports. Human preference filtering then produces evidence-linked training data for TTSJudge.}\label{fig:10}
\end{figure}

The TTSJudge framework follows an evidence construction--distillation--evaluation pipeline that transforms collaborative multi-model analyses into a single reward model for pairwise speech evaluation. It consists of three components:
\begin{itemize}
\item \textbf{REAL-Jury constructs evidence-linked reports.} As shown in Figure~\ref{fig:10}, two speech-understanding models independently analyze both candidate utterances, while a timestamp model aligns each utterance with the reference text to establish a shared time coordinate system. A coordinator then identifies disagreements and requests targeted follow-up analyses. The final report links local speech phenomena and affected dimensions to the overall preference.
\pagebreak[4]
\item \textbf{REAL-Judge distills these reports into a single reward model.} Structured evidence provides training supervision, while explicit temporal markers are added to the audio representations. LoRA fine-tuning enables the model to analyze local evidence and predict overall preference without needing REAL-Jury or human labels at inference.
\item \textbf{REAL-Eval provides a tiered benchmark.} The Standard set tests clear quality differences, while the Fine set focuses on subtle differences in prosody, pacing, and emotion between strong TTS systems.
\end{itemize}

\textbf{Performance and Analysis.} With MiMo-Audio as its backbone~\citep{mimoaudio2025}, TTSJudge achieves preference prediction accuracy of 84.43\% on REAL-Eval-Standard and 65.36\% on REAL-Eval-Fine, representing improvements of 16.01 and 11.41 percentage points over the baseline, respectively. Overall, TTSJudge outperforms open-source speech reward models including SpeechJudge~\citep{speechjudge2025} and UniSRM~\citep{unisrm2026}. In system-level evaluation, predicted win rates exhibit a Pearson correlation of 0.96 with human-annotated win rates. We release model weights, evaluation datasets, and inference code through Xing-Audio-TTSJudge\footnote{\url{https://github.com/XingChen-AGI/Xing-Audio-TTSJudge}}. 

The lower accuracy on REAL-Eval-Fine and calibration errors at extreme win rates indicate that subtle expressive differences remain challenging.

\FloatBarrier

\begingroup
\renewcommand{\topfraction}{0.95}
\renewcommand{\bottomfraction}{0.85}
\renewcommand{\textfraction}{0.05}
\renewcommand{\floatpagefraction}{0.75}
\setlength{\floatsep}{8pt plus 2pt minus 2pt}
\setlength{\textfloatsep}{10pt plus 2pt minus 2pt}
\setlength{\intextsep}{8pt plus 2pt minus 2pt}

\section{Xing-Audio ASR and TTS}\label{sec:xing-audio-asr-and-tts}

Xing-Audio develops LLM-based ASR and TTS systems for application-oriented speech understanding and generation. We present their technical designs and service interfaces, together with comparative evaluation of the ASR API that draws on the generative recognition framework in Section~\ref{sec:gsreval}.

\subsection{Xing-Audio ASR}\label{sec:xing-audio-asr}

Xing-Audio ASR~\citep{xingaudioasr} is a system-level service for Mandarin, English, and 60 Chinese dialects. It extends conventional transcription to dialect translation, disfluency removal, punctuation restoration, inverse text normalization, multilevel contextual enhancement, speaker diarization, and turn state detection. Its \textbf{generative speech recognition (GSR) model} uses an LLM-ASR architecture with a pretrained text LLM to generate accurate, task-appropriate outputs beyond literal transcription. We describe the GSR model and evaluate the API separately.

\pagebreak[4]
\subsubsection{Technical Approach}\label{sec:technical-approach}

Following the four-level GSR framework in Section~\ref{sec:gsreval}~\citep{gsreval2026}, the encoder–adapter–LLM architecture accommodates conventional ASR features (e.g., hotword adaptation, punctuation restoration) and complex deployment needs (e.g., disfluency removal, dialect transcription). These levels are defined for the \textbf{Xing-Audio 4.0 ASR API} as follows:

\begin{itemize}
\item \textbf{Level 0. Literal Transcription.} Performs conventional ASR.
\item \textbf{Level 1. Canonical Reformulation.} Changes the surface form while preserving the full meaning of the utterance. Operations include punctuation restoration, sentence segmentation, capitalization, and inverse text normalization (ITN).
\item \textbf{Level 2. Semantic Reformulation.} Extends reformulation to include transcript refinement, error correction, and speech translation.
\item \textbf{Level 3. Speech-Grounded Structuring.} Converts speech into structured semantic representations, including information extraction, intent representation, meeting summarization, speaker-attributed transcription, and structured JSON generation.
\end{itemize}

\begin{figure}[!htbp]
\centering
\includegraphics[width=\linewidth,height=.48\textheight,keepaspectratio]{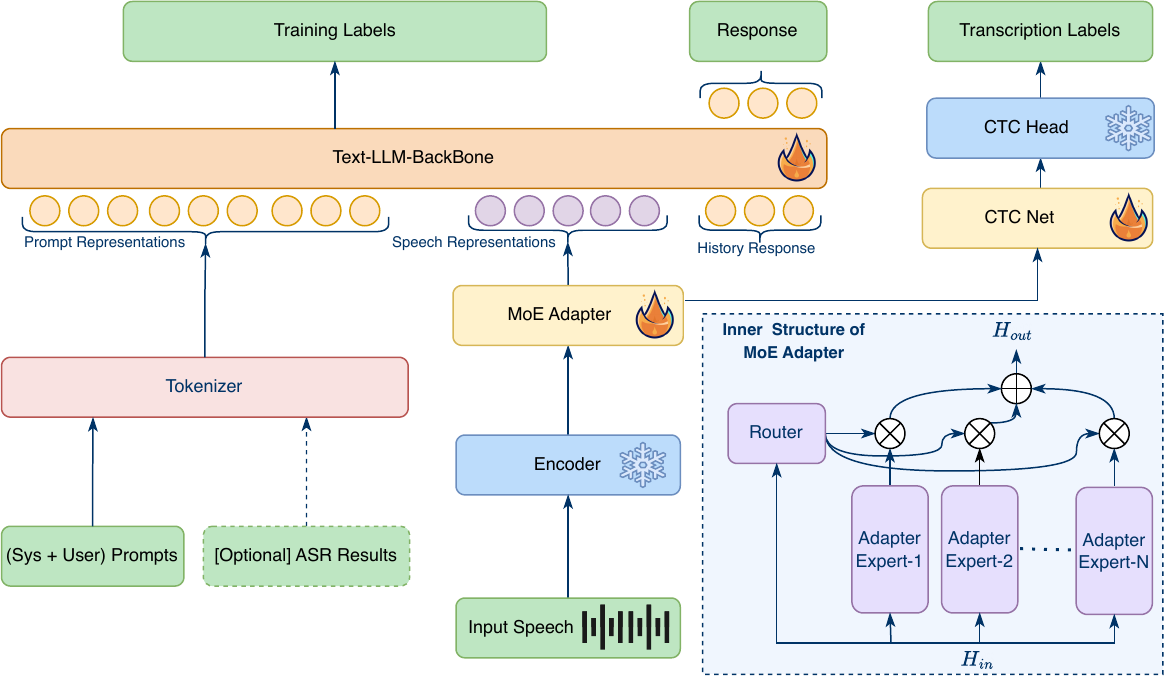}
\caption{Architecture of Xing-Audio 4.0 ASR. The encoder–adapter–LLM architecture uses an MoE adapter and an auxiliary CTC branch for speaker-aware speech transcription.}\label{fig:11}
\end{figure}

As shown in Figure~\ref{fig:11}, the system comprises an encoder, an adapter, auxiliary training modules, and a pretrained LLM. The \textbf{encoder} (600 million parameters) generates baseline ASR results to assist downstream GSR inference and extracts speech representations, with dynamic chunking supporting both streaming and non-streaming inference. The \textbf{adapter} uses a mixture-of-experts (MoE) architecture to better model language and dialect categories with varying data availability. The \textbf{LLM} is initialized from open-source pretrained weights and fine-tuned on Chinese dialect text to reduce multimodal adaptation costs and preserve its reasoning capabilities.

Training proceeds in three stages: modality alignment, supervised fine-tuning (SFT), and reinforcement learning (RL). 

\textbf{Stage 1: Modality Alignment.} This stage transfers the text LLM's language capabilities to general speech tasks using \textbf{ReCoT} (Repeat, Continuation, and Think). Repeat and Continuation guide autoregressive generation and preserve pretrained language capabilities via self-distilled QA. Think requires the model to reason within a \texttt{<think>} block before producing the final response, reducing hallucinations. The encoder and LLM backbone are frozen, and only the adapter is fine-tuned using LLM, CTC, and MoE losses.

\textbf{Stage 2: Supervised Fine-Tuning.} We fine-tune the adapter and LLM backbone for semantic reformulation. We reuse nearly one million hours of recognition data and hundreds of thousands of hours of long-form audio from Stage 1, augmented by hundreds of thousands of hours of Chinese dialect speech. After SFT, the model still shows behavioral deviations that likelihood objectives cannot easily fix. We further fine-tune it via group relative policy optimization (GRPO) \citep{deepseekmath2024} using reinforcement learning with verifiable rewards (RLVR) to mitigate instruction-following failures.

\textbf{Stage 3: Reinforcement Learning.} We fully fine-tune the adapter and LLM backbone while keeping the speech encoder frozen to reduce GPU memory usage. Training uses verl-omni with FSDP2 sharding and vLLM for rollouts. The reward uses continuous \(1 - \text{CER}\) as a dense accuracy signal to avoid vanishing within-group gradients, with format compliance serving as an independent gating condition.

At inference time, we use speculative decoding~\citep{specdecode2023} to reduce the latency of token-by-token autoregressive decoding. A lightweight draft model proposes multiple candidate tokens at once, and the target model verifies them in parallel. Specifically, the Domino head~\citep{domino2026} adjusts and samples each position using a GRU and a low-rank projection with minimal overhead.

\subsubsection{ASR Services}\label{sec:asr-services}

Xing-Audio ASR API addresses complex recognition and understanding needs in specialized domains, long conversations, and real-time interactions. Table~\ref{tab:5} summarizes its six capabilities.

\textbf{Multilevel Context Extension.} The API provides context at three levels: scenario (\texttt{context.prompt}), sentence (\texttt{context.dialogue}), and word (\texttt{context.hotwords}). It leverages the LLM's long-context reasoning to reduce errors in knowledge-intensive domains, including misrecognition of specialized terms and loss of references across turns.

\textbf{Controllable Text Generation.} The \texttt{option.smart\_level} parameter exposes three levels of text processing through a single interface, allowing users to tailor reformulation depth without integrating a separate LLM for transcript rewriting.

\textbf{Dialect Translation.} To avoid the latency and semantic loss of cascaded systems, the end-to-end translation architecture (\texttt{option.enable\_dialect\_trans}) integrates dialect recognition, semantic understanding, and Standard Mandarin generation directly in LLM decoding across 60 Chinese dialects.

\textbf{Speaker Diarization.} For single-channel recordings, the API integrates speaker diarization (\texttt{option.enable\_sd}) with physical channel separation and millisecond timestamps. Each structured utterance includes a globally consistent \texttt{speaker\_id}, enabling speaker-attributed dialogue without separate microphone tracks.

\textbf{Turn State Detection.} The streaming decoder combines acoustic and semantic cues to detect turn state (\texttt{turn\_state}) with low latency, bypassing a separate NLU endpointing module. This helps avoid interruptions during thinking pauses and confusion between backchannels and interruptions.

\textbf{Dynamic Hotword Update.} A reserved message type in the custom binary protocol allows clients to update hotwords dynamically during a streaming session over the same WebSocket connection.

\begin{table}[!htbp]
\centering
\caption{Core capabilities and interfaces of the Xing-Audio ASR API.}\label{tab:5}
\small
\setlength{\tabcolsep}{3.5pt}
\setlength{\ReportTableWidth}{\dimexpr\linewidth-4\tabcolsep\relax}
\renewcommand{\arraystretch}{1.16}
\begin{tabular}{@{}L{0.25\ReportTableWidth}L{0.32\ReportTableWidth}L{0.43\ReportTableWidth}@{}}
\toprule
Capability Group & Capabilities & API Interface \\
\midrule
Contextual recognition & Multilevel context extension & \texttt{context.prompt}, \texttt{context.dialogue}, \texttt{context.hotwords} \\
 & Dialect translation & \texttt{option.enable\_dialect\_trans} \\
\addlinespace[2pt]
Task-oriented text processing & Controllable text generation & \texttt{option.smart\_level} \\
 & Speaker diarization & \texttt{option.enable\_sd}, \texttt{speaker\_id} \\
\addlinespace[2pt]
Streaming interaction & Turn state detection & \texttt{turn\_state} \\
 & Dynamic hotword updates & Reserved WebSocket message type \\
\bottomrule
\end{tabular}
\end{table}

\subsubsection{API Service Performance}\label{sec:api-service-performance}

The evaluation covers general and telephone ASR, dialect recognition and translation, transcript refinement, contextual enhancement, speaker diarization, and turn state detection. Table~\ref{tab:6} summarizes task coverage across APIs. Each task uses a dedicated test subset with manual annotations, human translations, or verified reference transcripts, as appropriate.

\textbf{We report Xing-Audio 4.0 ASR API performance on public and internal test sets and call competing APIs directly for comparison. We release Xing-Audio-ASR-EvalKit, a toolkit for testing and comparing ASR APIs, to support reproducibility.}\footnote{\url{https://github.com/XingChen-AGI/Xing-Audio-ASR-EvalKit}}

\begin{table}[!htbp]
\centering
\caption{Task coverage of evaluated ASR APIs across dialect translation, intelligent text processing, contextual understanding, speaker diarization, and turn state detection.}\label{tab:6}
\small
\setlength{\tabcolsep}{3.5pt}
\setlength{\ReportTableWidth}{\dimexpr\linewidth-10\tabcolsep\relax}
\renewcommand{\arraystretch}{1.16}
\begin{tabular}{@{}L{0.2600000\ReportTableWidth}C{0.1300000\ReportTableWidth}C{0.1600000\ReportTableWidth}C{0.1600000\ReportTableWidth}C{0.1300000\ReportTableWidth}C{0.1600000\ReportTableWidth}@{}}
\toprule
\textbf{APIs} & \textbf{Dialect Translation} & \textbf{Intelligent Text Processing} & \textbf{Context Understanding} & \textbf{Speaker Diarization} & \textbf{Turn State Detection} \\
\midrule
\textbf{Xing-Audio 4.0 ASR API} & \ReportCheck{} & \ReportCheck{} & \ReportCheck{} & \ReportCheck{} & \ReportCheck{} \\
\textbf{Qwen-Audio-3.1-ASR-Flash} & \ReportCheck{} & \ReportCheck{} & \ReportCheck{} & \ReportCheck{} & \ReportCheck{} \\
\textbf{Doubao-\ReportHan{录音文件识别}2.0} & \ReportCross{} & \ReportCheck{} & \ReportCheck{} & \ReportCheck{} & \ReportCross{} \\
\textbf{Hy-ASR-3.0-preview} & \ReportCross{} & \ReportCross{} & \ReportCheck{} & \ReportCross{} & \ReportCross{} \\
\bottomrule
\end{tabular}
\end{table}

\paragraph{General and Telephone ASR}\label{sec:chinese-english-general-and-telephone-asr}

General recognition tests generalization and robustness across daily conversations, news, meetings, and educational content, with variation in speakers, speaking rates, accents, and recording environments. We adopt two general test sets: test\_meeting~\citep{wenetspeech2022} and librispeech\_clean~\citep{librispeech2015}.

Telephone ASR is a long-standing priority and continuous development direction for China Telecom. Compared with high-fidelity close-mic audio, telephone speech introduces narrowband transmission, channel distortion, background noise, and codec artifacts. Spontaneous conversations often include incomplete utterances, rate shifts, repetitions, pauses, and self-corrections. Regional accents, dialect pronunciations, and Chinese–English code-switching further challenge acoustic modeling, pronunciation adaptation, and language comprehension. Sustained work in data collection, model training, and deployment optimization has built expertise in narrowband recognition, accent adaptation, and spontaneous speech modeling.

We use four telephone test sets. HKUST~\citep{hkust2005,hkusttext2005} is a well-known Mandarin telephone speech and transcript corpus (LDC2005S15 / LDC2005T32), sampled at 8 kHz with 8-bit A-law encoding and separate recordings of each side. The IARPA Babel Cantonese Language Pack (IARPA-babel101b-v0.4c)~\citep{babel2016} was developed under the Intelligence Advanced Research Projects Activity (IARPA) Babel program, with recording and development primarily by Appen. It is widely used in low-resource NIST evaluations such as OpenASR and OpenKWS. Its narrowband audio is stored in SPHERE format at 8 kHz with 8-bit A-law encoding. Our two internal 6–8 kHz test sets come from customer service calls. Mandarin Telephone Conversation (Mandarin TC) covers spontaneous Mandarin speech, varying speaking rates, and complex acoustic conditions. Dialectal Telephone Conversation (Dialect TC) covers regional accents, dialect pronunciation and vocabulary, and mixed Mandarin-dialect speech. It assesses robustness to strong dialect accents and low signal-to-noise ratios on telephone channels.

\begin{table}[!htbp]
\centering
\caption{CER (\%) on general Chinese and English and telephone test sets.}\label{tab:7}
\footnotesize
\setlength{\tabcolsep}{2pt}
\setlength{\ReportTableWidth}{\dimexpr\linewidth-12\tabcolsep\relax}
\renewcommand{\arraystretch}{1.16}
\begin{tabular}{@{}L{0.2700000\ReportTableWidth}C{0.1300000\ReportTableWidth}C{0.1700000\ReportTableWidth}C{0.1000000\ReportTableWidth}C{0.1000000\ReportTableWidth}C{0.1100000\ReportTableWidth}C{0.1200000\ReportTableWidth}@{}}
\toprule
\textbf{APIs} & \textbf{test\_\allowbreak{}meeting} & \textbf{librispeech\_\allowbreak{}clean} & \textbf{BABEL} & \textbf{HKUST} & \textbf{dialect TC} & \textbf{mandarin TC} \\
\midrule
\textbf{Qwen-Audio-3.1-ASR-Flash} & \textbf{2.68} & 1.96 & 29.77 & 13.39 & 20.11 & 13.57 \\
\textbf{Qwen-Audio-3.1-ASR-Flash-Message} & 2.98 & \textbf{1.44} & 34.22 & 13.59 & 24.73 & 12.71 \\
\textbf{Doubao-\ReportHan{录音文件识别}2.0} & 5.47 & 3.07 & 54.14 & 13.53 & 17.55 & 14.89 \\
\textbf{Hy-ASR-3.0-preview} & 5.67 & 1.49 & 28.70 & \textbf{12.38} & 65.10 & 14.89 \\
\textbf{Qwen3-ASR-1.7B} & 5.86 & 1.90 & 43.04 & 14.08 & 11.90 & 17.93 \\
\textbf{Xing-Audio 4.0 ASR API} & 4.28 & 2.30 & \textbf{24.54} & 13.39 & \textbf{10.19} & \textbf{6.71} \\
\bottomrule
\end{tabular}
\end{table}

As shown in Table~\ref{tab:7}, for general Chinese and English ASR, the Xing-Audio 4.0 ASR API performs on par with leading industry APIs. It demonstrates stronger performance on telephone speech recognition. It performs best on BABEL and slightly trails the Hunyuan API on HKUST, where it is comparable to Doubao and Qwen-Audio-3.1. On internal telephone sets, it substantially outperforms the other leading APIs tested.

\pagebreak[4]
\paragraph{Multidialect ASR}\label{sec:multidialect-asr}
Dialect ASR is a distinctive capability for Chinese speech recognition, given dialect-specific vocabulary and substantial pronunciation and grammatical variation. Dialect recognition has long been a priority at China Telecom. In 2024, we developed a unified ASR model supporting multiple Chinese dialects and continue to refine it. We use GigaSpeechBench~\citep{gigaspeechbench2026}, covering six non-Mandarin dialect groups, test sets from WenetSpeech-Chuan, WenetSpeech-Yue, and WenetSpeech-Wu~\citep{wenetspeechchuan2025,wenetspeechyue2025,wenetspeechwu2026}, and the ChinaVoices Challenge test set~\citep{liao2026summary}. We also evaluate China Telecom's internal dialect data, including daily dialog and meetings.

\begin{figure}[!htbp]
\centering
\includegraphics[width=\linewidth,height=.55\textheight,keepaspectratio]{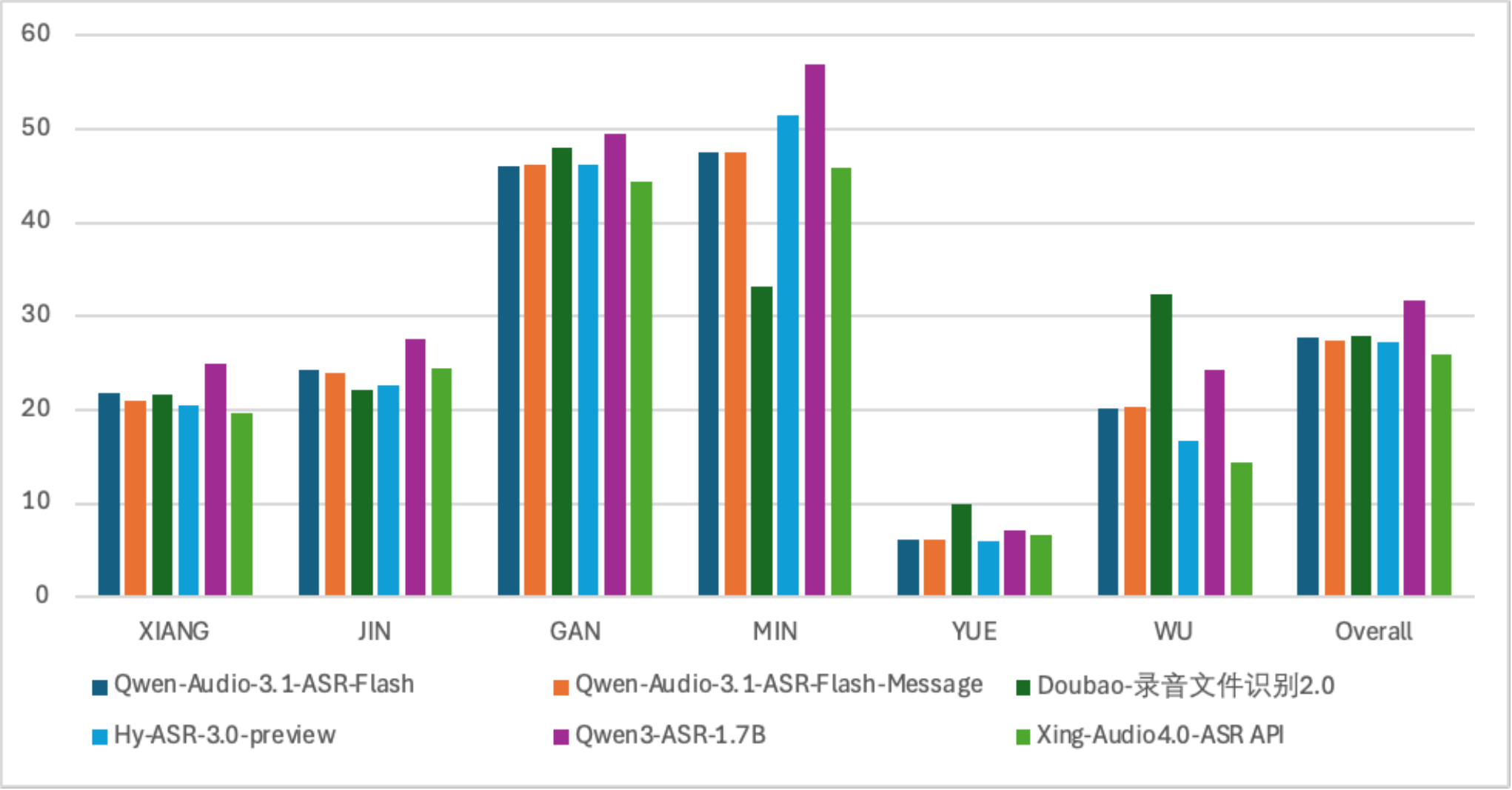}
\caption{CER (\%) of compared APIs on GigaSpeechBench dialect groups. Lower is better.}\label{fig:12}
\end{figure}

\begin{figure}[!htbp]
\centering
\includegraphics[width=\linewidth,height=.55\textheight,keepaspectratio]{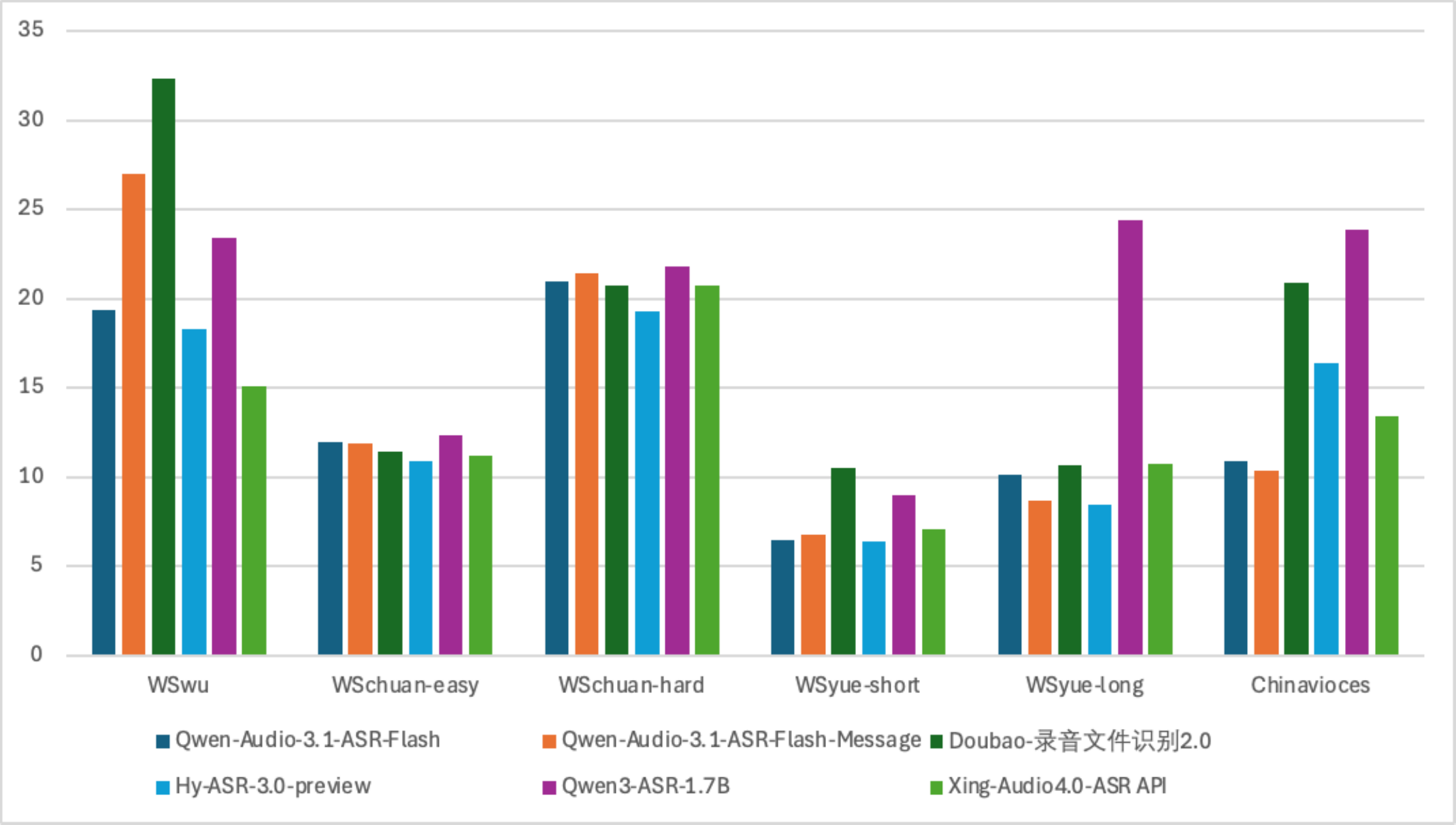}
\caption{CER (\%) of evaluated APIs on WenetSpeech dialect subsets and ChinaVoices. Lower is better.}\label{fig:13}
\end{figure}

\begin{table}[!htbp]
\centering
\caption{CER (\%) on internal dialect test sets.}\label{tab:10}
\footnotesize
\setlength{\tabcolsep}{2pt}
\setlength{\ReportTableWidth}{\dimexpr\linewidth-16\tabcolsep\relax}
\renewcommand{\arraystretch}{1.32}
\begin{tabular}{@{}L{0.2300000\ReportTableWidth}C{0.0980000\ReportTableWidth}C{0.0930000\ReportTableWidth}C{0.0980000\ReportTableWidth}C{0.0930000\ReportTableWidth}C{0.0970000\ReportTableWidth}C{0.0900000\ReportTableWidth}C{0.1030000\ReportTableWidth}C{0.0980000\ReportTableWidth}@{}}
\toprule
\multirow{2}{=}{\textbf{APIs}} & \multicolumn{8}{C{\dimexpr 0.7700000\ReportTableWidth+14\tabcolsep\relax}@{}}{\textbf{Internal Test Sets}} \\
\cmidrule(lr){2-9}
 & zhongshan\newline{}cantonese & Hakka\newline{}dialogue & chaoshan\newline{}dialogue & sichuan\newline{}meeting & guizhou\newline{}meeting & hunan\newline{}dialogue & hunan\newline{}meeting & shandong\newline{}dialogue \\
\midrule
\textbf{Qwen-Audio-3.1-ASR-Flash} & 19.53 & 26.97 & 34.47 & 12.27 & 15.18 & 25.54 & 15.69 & 15.46 \\
\textbf{Qwen-Audio-3.1-ASR-Flash-Message} & 22.11 & 14.20 & 19.17 & 12.42 & 16.08 & 21.49 & 11.00 & 15.98 \\
\textbf{Doubao-\ReportHan{录音文件识别}2.0} & 25.87 & 41.48 & 63.09 & 12.00 & 14.43 & 32.55 & 26.62 & 14.94 \\
\textbf{Hy-ASR-3.0-preview} & 32.61 & 18.50 & 18.65 & 12.32 & 14.39 & 31.05 & 9.73 & 15.23 \\
\textbf{Qwen3-ASR-1.7B} & 20.51 & 54.61 & 53.06 & 14.59 & 15.93 & 37.01 & 24.68 & 15.78 \\
\textbf{Xing-Audio 4.0 ASR API} & \textbf{17.07} & \textbf{10.08} & \textbf{12.8} & \textbf{9.27} & \textbf{12.68} & \textbf{16.99} & \textbf{8.05} & \textbf{10.54} \\
\bottomrule
\end{tabular}
\end{table}

On the public dialect test sets (Figures~\ref{fig:12} and~\ref{fig:13}), the Xing-Audio 4.0 ASR API is comparable to or somewhat more accurate than the Doubao, Qwen-Audio-3.1, and Hunyuan APIs overall. Its performance advantage is more pronounced on the internal test sets (Table~\ref{tab:10}).

\paragraph{Dialect Translation}\label{sec:dialect-translation}
Dialect translation complements recognition as a core semantic reformulation task. Public dialect translation datasets remain scarce. We sampled 1,000 utterances each from WenetSpeech-Chuan and WenetSpeech-Yue test sets for human translation, alongside the WenetSpeech-Wu speech translation test set and internal Cantonese and Southern Min translation sets. In Figures~\ref{fig:15}--\ref{fig:17}, we report BLEU~\citep{bleu2002}, the consistency score from the Qwen-Audio-3.1-ASR report~\citep{qwenaudio312026}, and the GSREval LLM-based scorer~\citep{gsreval2026}. The scoring pipeline will be released.

On public dialect translation sets, the Xing-Audio 4.0 ASR API slightly outperforms or matches the two Qwen API variants for Cantonese and Sichuanese, depending on the metric. On the internal Southern Min set, Xing-Audio leads on all three metrics. On the two internal Cantonese sets, it leads on consistency and DeepSeek ratings.

\begin{figure}[!p]
\centering
\captionsetup{hypcap=false,skip=3pt}

\includegraphics[
    width=.81\linewidth,
    height=.24\textheight,
    keepaspectratio
]{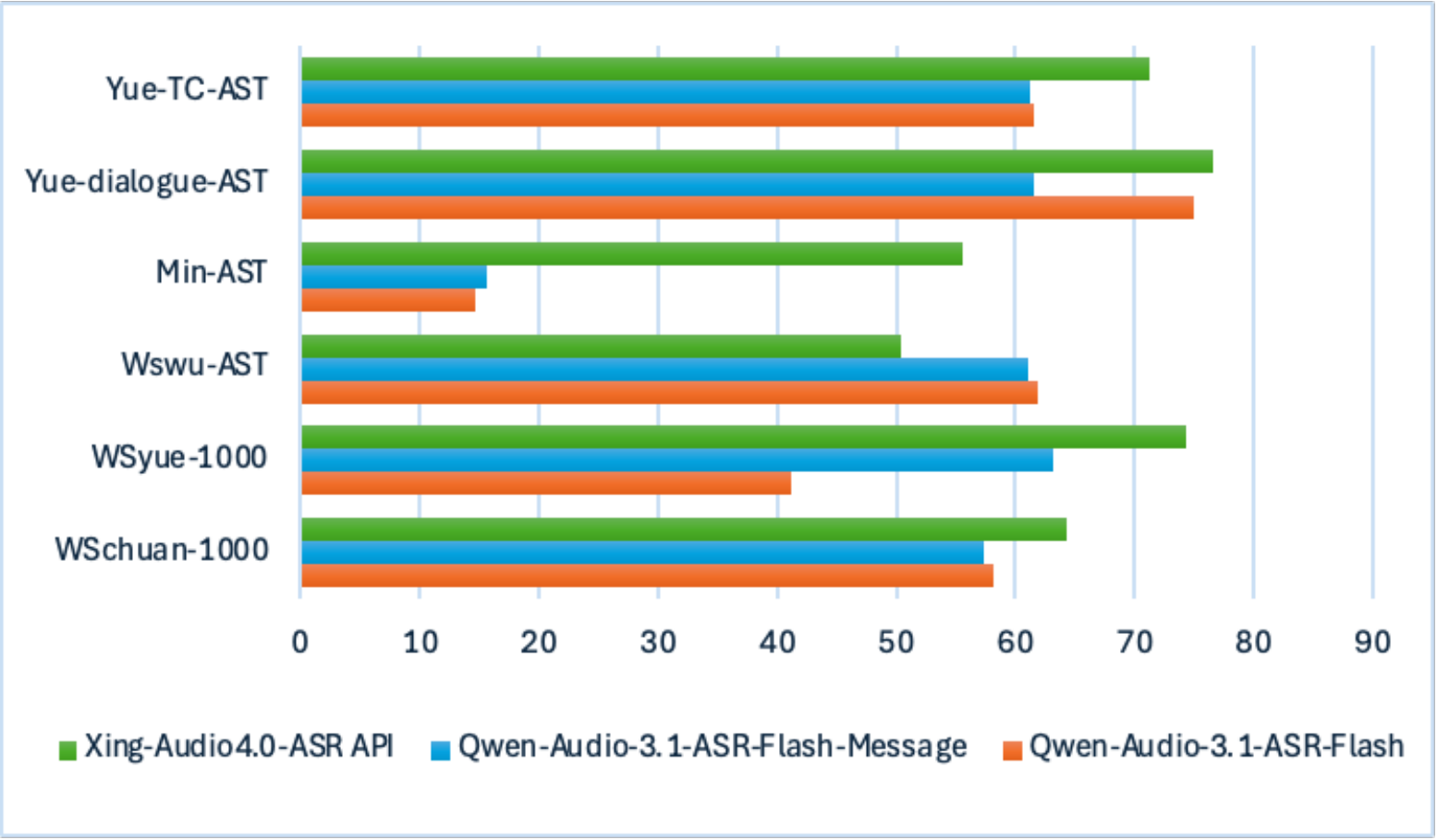}
\caption{Dialect translation quality measured by Qwen3.8 consistency scores.}
\label{fig:15}

\vspace{4pt}

\includegraphics[
    width=.81\linewidth,
    height=.24\textheight,
    keepaspectratio
]{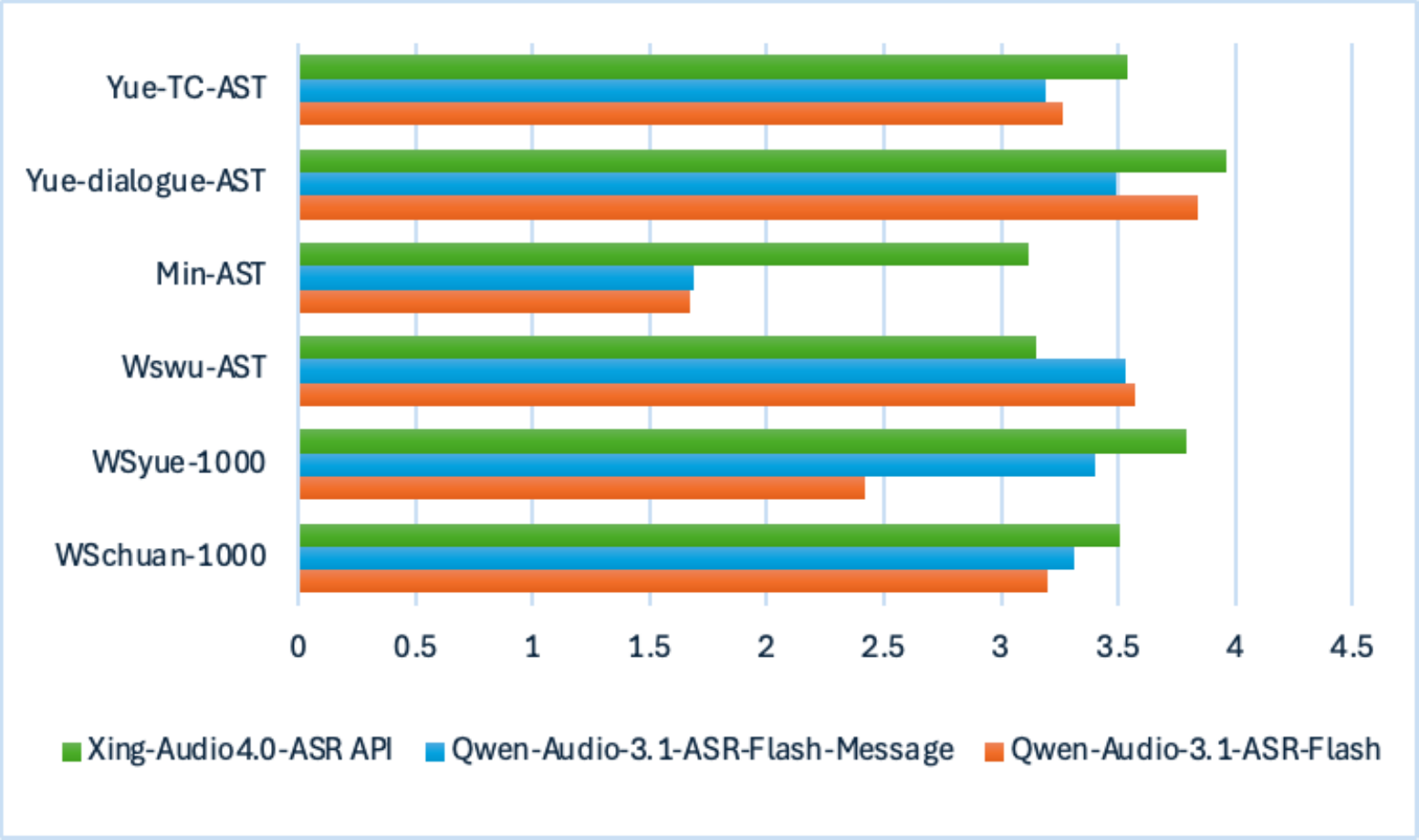}
\caption{Dialect translation quality measured by DeepSeek rating.}
\label{fig:16}

\vspace{4pt}
    \includegraphics[
        width=.81\linewidth,
        height=.24\textheight,
        keepaspectratio
    ]{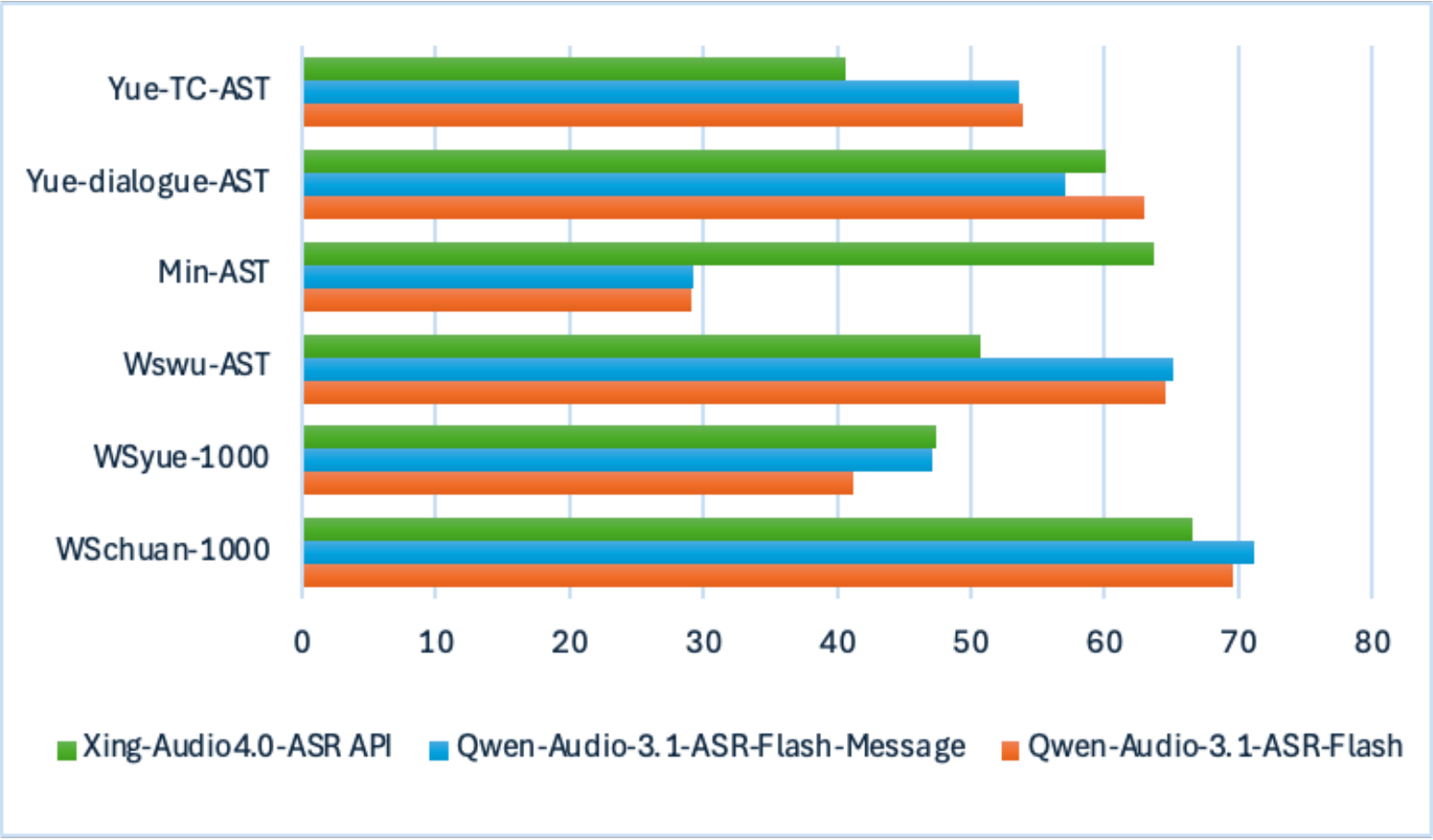}
    \caption{Dialect translation quality measured by BLEU.}
    \label{fig:17}
\end{figure}

\pagebreak[4]
\begingroup
\setlength{\baselineskip}{12pt}
\setlength{\parskip}{6pt}
\paragraph{Transcript Refinement}\label{sec:smart-text-summarization}
Intelligent text processing demonstrates \textbf{GSR Level 3. Semantic Reformulation}. The model preserves the original meaning while reorganizing colloquial, incomplete, or redundant speech into more fluent, standardized, and readable text. We use TestMeeting to evaluate transcript refinement that improves fluency and readability while preserving semantic fidelity. An LLM-based evaluator assesses semantic fidelity, fluency of expression, and overall comprehensibility. The evaluation prompts are provided in the open-source files.

\begin{table}[!htbp]
\centering
\caption{Transcript refinement quality by semantic fidelity, fluency, readability, and average score.}\label{tab:13}
\small
\setlength{\tabcolsep}{3.5pt}
\setlength{\ReportTableWidth}{\dimexpr\linewidth-8\tabcolsep\relax}
\renewcommand{\arraystretch}{1.16}
\begin{tabular}{@{}L{0.4500000\ReportTableWidth}C{0.1300000\ReportTableWidth}C{0.1400000\ReportTableWidth}C{0.1500000\ReportTableWidth}C{0.1300000\ReportTableWidth}@{}}
\toprule
\textbf{APIs} & \textbf{Fidelity} & \textbf{Fluency} & \textbf{Readability} & \textbf{Average} \\
\midrule
\textbf{Qwen-Audio-3.1-ASR-Flash} & 4.72 & 4.29 & 4.17 & 4.39 \\
\textbf{Qwen-Audio-3.1-ASR-Flash-Message} & \textbf{4.82} & 4.39 & 4.33 & 4.51 \\
\textbf{Doubao-\ReportHan{录音文件识别}2.0} & 4.63 & 4.44 & 4.26 & 4.44 \\
\textbf{Xing-Audio 4.0 ASR API, smart\_\allowbreak{}level = 0} & 4.71 & 4.28 & 4.16 & 4.38 \\
\textbf{Xing-Audio 4.0 ASR API, smart\_\allowbreak{}level = 1} & 4.71 & 4.89 & 4.65 & 4.75 \\
\textbf{Xing-Audio 4.0 ASR API, smart\_\allowbreak{}level = 2} & 4.70 & \textbf{4.97} & \textbf{4.69} & \textbf{4.79} \\
\bottomrule
\end{tabular}
\end{table}

As Table~\ref{tab:13} shows, refinement levels 1 and 2 achieve the highest average scores, with the largest gains in fluency and readability.

The API offers three refinement settings. Level 0 disables refinement and corrects only potential ASR punctuation or ITN errors. Level 1 removes fillers and other speech disfluencies and corrects recognition errors. Level 2 adds formatting normalization and, for constructions involving negation or similar logic, outputs the final intended result. In the API outputs, fluency and comprehensibility improve as refinement increases, while semantic fidelity varies slightly.

\par
\pagebreak[4]
\endgroup
\paragraph{Contextual Enhancement}\label{sec:contextual-enhancement}
To evaluate contextual enhancement in the Xing-Audio 4.0 ASR API, we measure overall recognition accuracy and named entity recognition errors, using the open ContextASR set~\citep{contextasr2025} and the GSR-PACE test set described in GSREval~\citep{gsreval2026}.

\begin{table}[!htbp]
\centering
\caption{Context-aware ASR results on ContextASR with coarse- and fine-grained context.}\label{tab:14}
\footnotesize
\setlength{\tabcolsep}{2pt}
\setlength{\ReportTableWidth}{\dimexpr\linewidth-18\tabcolsep\relax}
\renewcommand{\arraystretch}{1.16}
\begin{tabular}{@{}L{0.2200000\ReportTableWidth}C{0.0830000\ReportTableWidth}C{0.0920000\ReportTableWidth}C{0.0850000\ReportTableWidth}C{0.0830000\ReportTableWidth}C{0.0920000\ReportTableWidth}C{0.0850000\ReportTableWidth}C{0.0830000\ReportTableWidth}C{0.0920000\ReportTableWidth}C{0.0850000\ReportTableWidth}@{}}
\toprule
\multirow{2}{=}{\textbf{APIs}} & \multicolumn{3}{C{\dimexpr 0.2600000\ReportTableWidth+4\tabcolsep\relax}}{\textbf{noctx}} & \multicolumn{3}{C{\dimexpr 0.2600000\ReportTableWidth+4\tabcolsep\relax}}{\textbf{+coarse-grained ctx}} & \multicolumn{3}{C{\dimexpr 0.2600000\ReportTableWidth+4\tabcolsep\relax}@{}}{\textbf{+fine-grained ctx}} \\
\cmidrule(lr){2-4} \cmidrule(lr){5-7} \cmidrule(lr){8-10}
 & \textbf{WER} & \textbf{NE-WER} & \textbf{NE-FNR} & \textbf{WER} & \textbf{NE-WER} & \textbf{NE-FNR} & \textbf{WER} & \textbf{NE-WER} & \textbf{NE-FNR} \\
\midrule
\textbf{Qwen-Audio-3.1-ASR-Flash} & 1.29 & 9.43 & 9.78 & 1.28 & 9.44 & 9.76 & 1.29 & 9.45 & 9.84 \\
\textbf{Qwen-Audio-3.1-ASR-Flash-Message} & 3.01 & 10.55 & 10.75 & 2.98 & 10.6 & 10.61 & 2.89 & 10.46 & 10.66 \\
\textbf{Doubao-\ReportHan{录音文件识别}2.0} & 2.37 & 11.31 & 14.87 & 2.38 & 11.28 & 14.82 & 2.37 & 11.29 & 14.85 \\
\textbf{Hy-ASR-3.0-preview} & 1.35 & 9.77 & 11.17 & 1.36 & 9.77 & 11.18 & \textbf{1.25} & \textbf{7.04} & \textbf{4.26} \\
\textbf{Xing-Audio 4.0 ASR API} & 3.71 & 23.6 & 43.88 & 3.64 & 23.01 & 42.61 & 2.32 & 10.32 & 12.84 \\
\bottomrule
\end{tabular}
\end{table}

\begin{table}[!htbp]
\centering
\caption{Context-aware ASR results on GSR-PACE under different context sources.}\label{tab:15}
\small
\setlength{\tabcolsep}{3.5pt}
\setlength{\ReportTableWidth}{\dimexpr\linewidth-10\tabcolsep\relax}
\renewcommand{\arraystretch}{1.16}
\begin{tabular}{@{}L{0.3200000\ReportTableWidth}C{0.1000000\ReportTableWidth}C{0.1700000\ReportTableWidth}C{0.1200000\ReportTableWidth}C{0.1200000\ReportTableWidth}C{0.1700000\ReportTableWidth}@{}}
\toprule
\textbf{APIs} & \textbf{noctx} & \textbf{+long context} & \textbf{+hotwords} & \textbf{+dialogue} & \textbf{+domain} \\
\midrule
\textbf{Qwen-Audio-3.1-ASR-Flash} & 5.93 & 5.98 & 4.52 & 5.72 & 6.00 \\
\textbf{Qwen-Audio-3.1-ASR-Flash-Message} & 5.94 & 5.93 & 5.86 & 5.84 & 6.03 \\
\textbf{Doubao-\ReportHan{录音文件识别}2.0} & 9.17 & 6.82 & 7.5 & 7.11 & 8.84 \\
\textbf{Hy-ASR-3.0-preview} & \textbf{5.57} & 5.51 & 5.05 & 5.56 & \textbf{5.57} \\
\textbf{Xing-Audio 4.0 ASR API} & 6.99 & \textbf{4.92} & \textbf{3.06} & \textbf{4.14} & 6.70 \\
\bottomrule
\end{tabular}
\end{table}

On ContextASR (Table~\ref{tab:14}), fine-grained context reduces the WER of Xing-Audio 4.0 ASR from 3.71\% to 2.32\% and NE-WER from 23.60\% to 10.32\%, demonstrating substantial gains from detailed contextual information. On GSR-PACE (Table~\ref{tab:15}), Xing-Audio achieves the lowest reported error rates among the evaluated APIs when long context, hotwords, or dialogue history are provided.

The Xing-Audio 4.0 ASR API also supports speaker diarization and turn state detection, which align with Level 4, Speech-Grounded Structuring.

\paragraph{Speaker Diarization}\label{sec:speaker-diarization}
Speaker diarization is important in meetings and telephone conversations. We evaluate on public Chinese speech datasets AISHELL-4~\citep{aishell42021}, AliMeeting~\citep{alimeeting2022}, and RAMC~\citep{ramc2022}. The metrics are diarization error rate (DER) and time-constrained minimum-permutation word error rate (tcpWER)~\citep{meeteval2023}, which accounts for speaker and recognition errors together. We also use two internal telephone sets containing real noise, accents, and other challenging conditions.

\begin{table}[!htbp]
\centering
\caption{Speaker diarization performance (DER and tcpWER) on AISHELL-4, AliMeeting and RAMC.}\label{tab:16}
\small
\setlength{\tabcolsep}{3.5pt}
\setlength{\ReportTableWidth}{\dimexpr\linewidth-12\tabcolsep\relax}
\renewcommand{\arraystretch}{1.14}
\begin{tabular}{@{}L{0.3200640\ReportTableWidth}C{0.1133227\ReportTableWidth}C{0.1133227\ReportTableWidth}C{0.1133227\ReportTableWidth}C{0.1133227\ReportTableWidth}C{0.1133227\ReportTableWidth}C{0.1133227\ReportTableWidth}@{}}
\toprule
\multirow{2}{=}{\textbf{APIs}} & \multicolumn{2}{C{\dimexpr 0.2266453\ReportTableWidth+2\tabcolsep\relax}}{\textbf{AISHELL-4}} & \multicolumn{2}{C{\dimexpr 0.2266453\ReportTableWidth+2\tabcolsep\relax}}{\textbf{AliMeeting}} & \multicolumn{2}{C{\dimexpr 0.2266453\ReportTableWidth+2\tabcolsep\relax}@{}}{\textbf{RAMC}} \\
\cmidrule(lr){2-3} \cmidrule(lr){4-5} \cmidrule(lr){6-7}
 & \textbf{tcpWER} & \textbf{DER} & \textbf{tcpWER} & \textbf{DER} & \textbf{tcpWER} & \textbf{DER} \\
\midrule
\textbf{Mai-2-Transcribe} & 38.71 & 19.64 & 29.28 & 19.35 & 15.81 & 7.29 \\
\textbf{Elevenlab-Scribe-v2} & 35.25 & 18.40 & 34.94 & 22.49 & 19.50 & 8.91 \\
\textbf{Doubao Recorded File Recognition 2.0} & 26.85 & 13.36 & 31.03 & 21.90 & 29.98 & 17.75 \\
\textbf{Qwen-Audio-3.1-Flash-Filetrans} & 20.09 & 11.56 & 33.08 & 20.28 & 19.27 & 9.00 \\
\textbf{MOSS-Transcribe-Diarize-pro} & 18.30 & 6.57 & \textbf{15.49} & 5.68 & \underline{21.24} & \underline{17.48} \\
\textbf{VibeVoice-ASR-7b} & 23.87 & 12.90 & 37.60 & 27.50 & 18.50 & 13.29 \\
\textbf{Xing-Audio 4.0 ASR API} & \textbf{15.01} & \textbf{4.61} & 15.89 & \textbf{5.56} & \textbf{15.49} & \textbf{5.90} \\
\bottomrule
\end{tabular}
\end{table}

\begin{table}[!htbp]
\centering
\caption{Speaker diarization performance (DER) on telephone and internal test sets.}\label{tab:17}
\small
\setlength{\tabcolsep}{3.5pt}
\setlength{\ReportTableWidth}{\dimexpr\linewidth-6\tabcolsep\relax}
\renewcommand{\arraystretch}{1.14}
\begin{tabular}{@{}L{0.4400000\ReportTableWidth}C{0.1600000\ReportTableWidth}C{0.2000000\ReportTableWidth}C{0.2000000\ReportTableWidth}@{}}
\toprule
\textbf{APIs} & \textbf{CallHome} & \textbf{Hunan} & \textbf{Sichuan} \\
\midrule
\textbf{Mai-2-Transcribe} & 18.46 & 17.55 & 8.98 \\
\textbf{Elevenlab-Scribe-v2} & \underline{33.14} & 20.90 & 12.72 \\
\textbf{Doubao-seedasr-2.0} & 55.86 & 31.26 & 22.47 \\
\textbf{Qwen-3.1-ASR-Flash-Filetrans} & 25.86 & 22.80 & 13.27 \\
\textbf{MOSS-Transcribe-Diarize-pro} & \underline{18.12} & \underline{17.73} & \underline{19.61} \\
\textbf{VibeVoice-ASR-7b} & 18.99 & 25.15 & 16.41 \\
\textbf{Xing-Audio 4.0 ASR API} & \textbf{14.67} & \textbf{15.22} & \textbf{8.33} \\
\bottomrule
\end{tabular}
\end{table}

As shown in Tables~\ref{tab:16} and~\ref{tab:17}, the Xing-Audio 4.0 ASR API achieves the lowest reported DER on all six test sets. Underlined results indicate that the respective API withheld outputs for some utterances due to safety controls. These scores are computed only for utterances with valid outputs and are not strictly comparable with scores on the complete test set.

\paragraph{Turn State Detection}\label{sec:turn-state-detection}
Natural turn-taking relies on acoustic cues such as prosody and final intonation, as well as semantic cues, to predict when to take a turn or provide feedback before the speaker has finished.

The Xing-Audio 4.0 ASR API uses streaming ASR output and transcript-completion training for an efficient turn state prediction model. If the acoustics indicate a completed turn, the model can fill in missing final words from an incomplete streaming transcript and output <complete>. If the acoustics indicate an ongoing turn, the model can output <incomplete> even when the ASR text appears complete.

We selected the public EasyTurn-zh and EasyTurn-en test sets~\citep{easyturn} and aligned their output states. We will release the labels and evaluation methods for both sets.

Tables~\ref{tab:18} and~\ref{tab:19} show that turn state detection in the Xing-Audio 4.0 ASR API is broadly on par with real-time industry APIs and shows a clear advantage in dialectal end-of-turn detection.

\begin{table}[!htbp]
\centering
\caption{Turn state detection accuracy on EasyTurn-zh and EasyTurn-en.}\label{tab:18}
\footnotesize
\setlength{\tabcolsep}{2pt}
\setlength{\ReportTableWidth}{\dimexpr\linewidth-12\tabcolsep\relax}
\renewcommand{\arraystretch}{1.14}
\begin{tabular}{@{}L{0.2300046\ReportTableWidth}C{0.1283326\ReportTableWidth}C{0.1283326\ReportTableWidth}C{0.1283326\ReportTableWidth}C{0.1283326\ReportTableWidth}C{0.1283326\ReportTableWidth}C{0.1283326\ReportTableWidth}@{}}
\toprule
\multirow{2}{=}{\textbf{APIs}} & \multicolumn{4}{C{\dimexpr 0.5133303\ReportTableWidth+6\tabcolsep\relax}}{\textbf{Easyturn-zh}} & \multicolumn{2}{C{\dimexpr 0.2566651\ReportTableWidth+2\tabcolsep\relax}@{}}{\textbf{Easyturn-en}} \\
\cmidrule(lr){2-5} \cmidrule(lr){6-7}
 & \textbf{ACC}\newline{}\textbf{[complete]} & \textbf{ACC}\newline{}\textbf{[incomplete]} & \textbf{ACC}\newline{}\textbf{[backchannel]} & \textbf{ACC}\newline{}\textbf{[interrupt]} & \textbf{ACC}\newline{}\textbf{[complete]} & \textbf{ACC}\newline{}\textbf{[incomplete]} \\
\midrule
\textbf{EasyTurn}
& 96.33 & \textbf{97.67} & 91.00 & \textbf{98.00} & -- & -- \\
\textbf{SoulX-Duplug~\citep{yan2026soulx}}
& 89.33 & 79.33 & -- & -- & 77.67 & \textbf{88.96} \\
\textbf{X2-Turn}
& 91.00 & 93.00 & \textbf{96.00} & -- & 92.10 & 84.60 \\
\textbf{Qwen-Audio-3.1-Realtime}
& 94.67 & 90.67 & 80.00 & 97.00 & \textbf{99.69} & 83.61 \\
\textbf{Step-Audio-3-Realtime}
& 88.33 & 86.33 & 44.00 & 80.00 & 94.03 & 82.61 \\
\textbf{Xing-Audio4.0-ASR}
& \textbf{97.67} & 94.33 & 89.00 & \textbf{98.00} & \textbf{97.48} & 72.57 \\
\bottomrule
\end{tabular}
\end{table}

\begin{table}[!htbp]
\centering
\caption{Turn state detection accuracy on internal media, Cantonese, and Shanghainese test sets.}\label{tab:19}
\small
\setlength{\tabcolsep}{3.5pt}
\setlength{\ReportTableWidth}{\dimexpr\linewidth-6\tabcolsep\relax}
\renewcommand{\arraystretch}{1.14}
\begin{tabular}{@{}L{0.4900000\ReportTableWidth}C{0.1300000\ReportTableWidth}C{0.1800000\ReportTableWidth}C{0.2000000\ReportTableWidth}@{}}
\toprule
\multirow{2}{=}{\textbf{APIs}} & \multicolumn{3}{C{\dimexpr 0.5100000\ReportTableWidth+4\tabcolsep\relax}@{}}{\textbf{Internal Test Sets}} \\
\cmidrule(lr){2-4}
 & \textbf{ACC}\newline{}\textbf{(media)} & \textbf{ACC}\newline{}\textbf{(cantonese)} & \textbf{ACC}\newline{}\textbf{(shanghainese)} \\
\midrule
\textbf{Easyturn} & 81.34 & - & - \\
\textbf{X2-Turn} & 67.18 & 36.81 & 15.75 \\
\textbf{Qwen audio 3.1 realtime plus (smart\_\allowbreak{}turn\_\allowbreak{}v2)} & 92.35 & 78.55 & 81.1 \\
\textbf{stepaudio3-realtime} & 84.33 & 62.99 & 76.38 \\
\textbf{Xing-Audio 4.0 ASR API} & \textbf{98.92} & \textbf{81.08} & \textbf{83.86} \\
\bottomrule
\end{tabular}
\end{table}

\FloatBarrier
\clearpage

\subsection{Xing-Audio TTS}\label{sec:xing-audio-tts}

Xing-Audio TTS is designed for compositional, controllable speech generation. Speaker identity, linguistic content, language and accent, expressive style, and paralinguistic behavior are tightly coupled in natural speech. The framework combines structured attribute supervision, cross-sample pairing, and multidimensional conditioning to address this problem.

\subsubsection{Technical Approach}\label{sec:technical-approach-1}

Figure~\ref{fig:18} summarizes the TTS architecture. Three techniques connect attribute learning to speech generation.

\begin{figure}[H]
\centering
\includegraphics[width=\linewidth,height=.55\textheight,keepaspectratio]{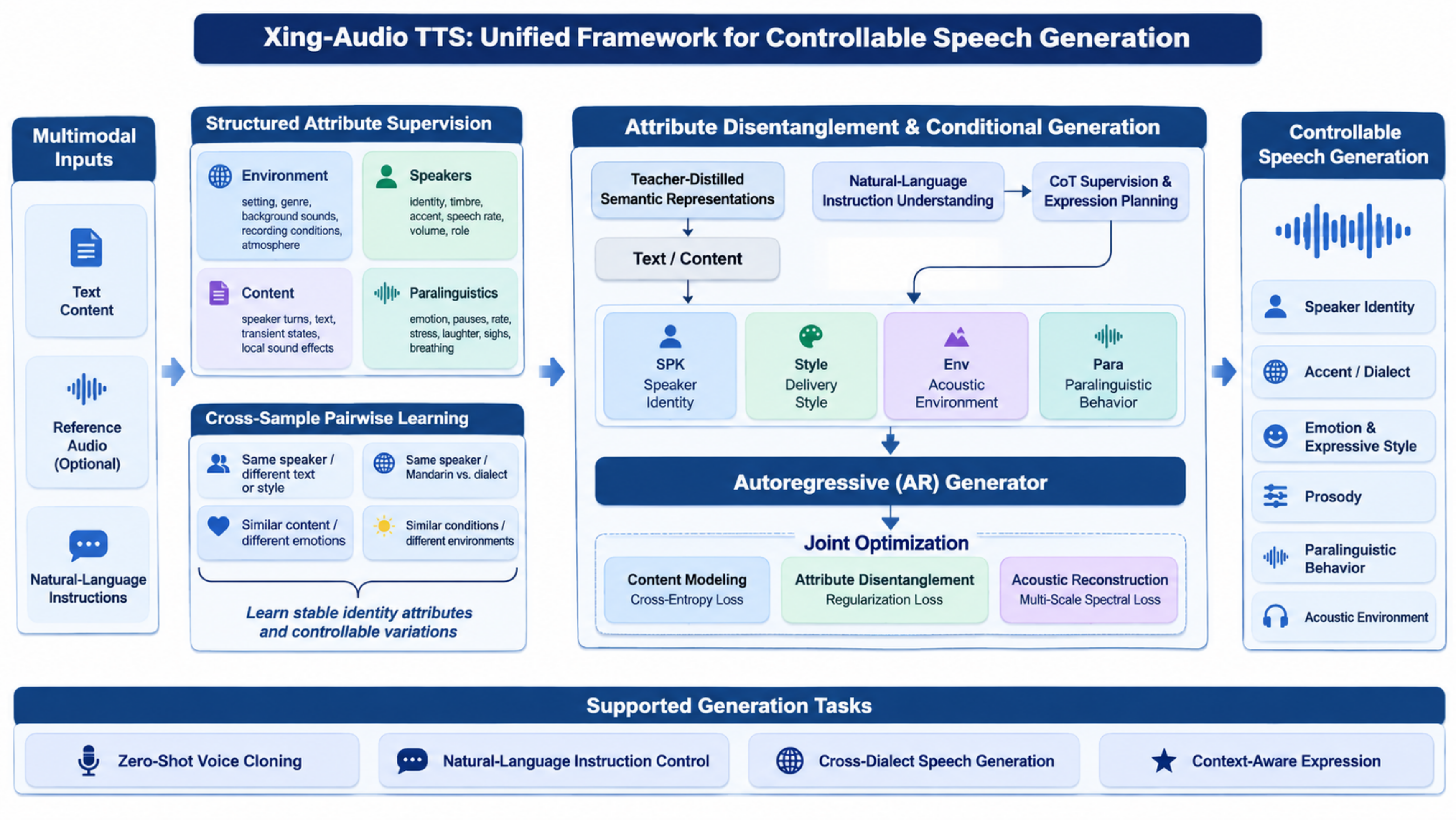}
\caption{Overview of Xing-Audio TTS.}\label{fig:18}
\end{figure}

\textbf{Structured Data \& Pairwise Comparisons.} We annotate four levels of speech attributes: Environment (acoustic conditions), Speakers (identity and role), Content (time-ordered speech), and Paralinguistic (fine-grained expressions). We pair samples across texts, styles, dialects, and environments. These comparisons provide supervision for which attributes should remain stable and which may vary with the generation request. Table~\ref{tab:20} summarizes the supervision at each level.

\begin{table}[H]
\centering
\caption{Supervision hierarchy of speech attributes in Xing-Audio TTS.}\label{tab:20}
\small
\setlength{\tabcolsep}{3.5pt}
\setlength{\ReportTableWidth}{\dimexpr\linewidth-6\tabcolsep\relax}
\renewcommand{\arraystretch}{1.16}
\begin{tabular}{@{}L{0.1800000\ReportTableWidth}L{0.2400000\ReportTableWidth}L{0.2300000\ReportTableWidth}L{0.3500000\ReportTableWidth}@{}}
\toprule
\textbf{Description Layer} & \textbf{Supervision Target} & \textbf{Temporal Scope} & \textbf{Key Information} \\
\midrule
Environment & Overall acoustic conditions & Global attributes spanning the recording & Scene, genre, background audio, recording conditions, and overall atmosphere \\
Speakers & Speaker identity and role attributes & Relatively stable attributes associated with a speaker role & Gender, age, voice timbre, accent, baseline speaking rate and volume, and character profile \\
Content & Time-ordered speech content & Recorded segment by segment in chronological order & Speaker turns, text content, instantaneous state, and local sound effects \\
Paralinguistic & Fine-grained expressive behaviors & Aligned to specific speech segments & Emotion, pauses, speaking rate, stress, laughter, sighing, and breathing \\
\bottomrule
\end{tabular}
\end{table}

\newpage
\begingroup
\setlength{\baselineskip}{12.5pt}
\setlength{\parskip}{8pt}
\textbf{Attribute Disentanglement \& Conditional Generation.} An autoregressive architecture uses semantic representations distilled from a teacher model to strengthen content modeling. Separate speaker identity (SPK) and expressive style (Style) conditioning modules are designed to reduce interference among voice timbre, content, and delivery. Joint optimization targets text accuracy, controllability, and naturalness.

\textbf{Language Instructions \& Expression Planning.} Chain-of-thought (CoT) supervision and expression planning convert natural language instructions and context into structured conditions for speaker identity, language and accent, expressive intent, emotion, prosody, paralinguistic behavior, and the acoustic environment, mapping complex requests to actionable conditioning.

The framework is designed to support the following generation tasks.

\begin{itemize}
\item \textbf{Zero-Shot Voice Cloning.} Condition synthesis on reference audio to transfer speaker identity and timbre to new text without speaker-specific training.
\item \textbf{Natural Language Instruction Control.} Use natural language instructions to specify emotion, expressive style, speaking rate, prosody, and paralinguistic behaviors such as laughter and sighing.
\item \textbf{Cross-Dialect Speech Generation.} Generate speech in different dialects while preserving speaker identity.
\item \textbf{Context-Aware Expression.} Use dialogue history, speaker role, and communicative intent to condition tone, emotion, and delivery.
\end{itemize}

\subsubsection{TTS Services}\label{sec:tts-services}

The current API exposes five service capabilities for speech synthesis, summarized in Table~\ref{tab:21}.

\textbf{Unified Non-Incremental and Incremental Synthesis.} A persistent, full-duplex WebSocket connection supports both complete-text synthesis (\texttt{request-oneshot}) and incremental synthesis (\texttt{request-start}, \texttt{request-append}, and \texttt{request-end}). Clients can switch between fixed-text and incremental LLM response synthesis on the same connection, reducing connection overhead.

\textbf{Audio–Text Synchronization.} The service emits structured sentence-level data during synthesis, including a sequence number (\texttt{seq}), text (\texttt{text}), and start/end timestamps (\texttt{begin\_time} and \texttt{end\_time}), enabling alignment for subtitle highlighting and avatar lip-sync without a separate forced aligner.

\textbf{Context-Aware Text Colloquialization.} The \texttt{style.oral\_level} parameter requests conversational delivery for long-form narration, including adjustments to phrasing and pauses without manual SSML pause annotation.

\textbf{Explicit Emotion Control.} Clients can specify a target emotion per request or per session (\texttt{option.emotion}) to adjust prosody, stress, and expressive intensity according to interaction intent.

\textbf{Voice-Routed Multilingual Synthesis.} The voice ID (\texttt{voice}) routes requests to language- or dialect-specific voices through a common interface.

\textbf{Planned Capabilities.} Single-voice cross-dialect synthesis and more advanced context-aware synthesis remain in development.

Single-voice cross-dialect synthesis and natural language instruction-controlled synthesis are currently under development, with API releases planned in the near term.

\par
\endgroup
\clearpage
\begin{table}[H]
\centering
\caption{Xing-Audio TTS service interfaces and research capabilities.}\label{tab:21}
\small
\setlength{\tabcolsep}{3.5pt}
\setlength{\ReportTableWidth}{\dimexpr\linewidth-4\tabcolsep\relax}
\renewcommand{\arraystretch}{1.32}
\begin{tabular}{@{}L{0.24\ReportTableWidth}L{0.39\ReportTableWidth}L{0.37\ReportTableWidth}@{}}
\toprule
Capability Group & Capabilities & Interface / Conditioning \\
\midrule
Streaming synthesis & Non-incremental and incremental synthesis; real-time audio streaming & Unified WebSocket protocol \\
 & Audio–text synchronization & Text and timestamp events \\
\addlinespace[2pt]
Expressive synthesis & Text colloquialization & \texttt{style.oral\_level} \\
 & Emotion control & \texttt{option.emotion} \\
\addlinespace[2pt]
Multilingual synthesis & Language and dialect voice routing & \texttt{voice} \\
\addlinespace[2pt]
Reference-guided synthesis & Zero-shot voice cloning, context-aware expression & Reference audio, contextual conditioning \\
\bottomrule
\end{tabular}
\end{table}

\endgroup

\FloatBarrier
\section{From Capabilities to Real-World Adaptation}\label{sec:from-capabilities-to-real-world-adaptation}

Different speech applications place different demands on recognition, generation, and interaction. Table~\ref{tab:application-scenarios} illustrates representative application scenarios and the corresponding capabilities of the Xing-Audio technology stack.

\begin{table}[!htbp]
\centering
\caption{Application scenarios and corresponding speech capabilities.}\label{tab:application-scenarios}
\small
\setlength{\tabcolsep}{4pt}
\setlength{\ReportTableWidth}{\dimexpr\linewidth-4\tabcolsep\relax}
\renewcommand{\arraystretch}{1.25}
\begin{tabular}{@{}L{.40\ReportTableWidth}L{.24\ReportTableWidth}L{.36\ReportTableWidth}@{}}
\toprule
\textbf{Application Scenario} & \textbf{Key Requirements} & \textbf{Relevant Capabilities} \\
\midrule
\textbf{Forensic Review \& Quality Assurance}\newline Faithful records of conversations and calls. & Content fidelity & Verbatim ASR, contextual recognition \\
\addlinespace[5pt]
\textbf{Meeting Transcription \& Archiving}\newline Readable, speaker-attributed meeting records. & Readability, speaker attribution & Diarization, transcript refinement, structured outputs \\
\addlinespace[5pt]
\textbf{Regional Speech Services}\newline Voice services for local dialect speakers. & Dialect coverage & Dialect ASR, translation, dialect-specific TTS \\
\addlinespace[5pt]
\textbf{Real-Time Spoken Interaction}\newline Voice assistants, AI companions, and digital avatars. & Responsiveness, context awareness & Streaming ASR/TTS, turn-state detection \\
\addlinespace[5pt]
\textbf{Long-Form Narration}\newline Audiobooks, educational content, and spoken media. & Naturalness, consistency & Text colloquialization, expressive synthesis, audio--text synchronization \\
\addlinespace[5pt]
\textbf{Personalized Speech \& Dubbing}\newline Customized voices and multilingual content creation. & Speaker consistency, controllability & Voice cloning; cross-dialect synthesis and instruction control (upcoming APIs) \\
\bottomrule
\end{tabular}
\end{table}

The appropriate combination of capabilities depends on the intended use. For tasks requiring faithful speech records, transcript refinement must respect the original content~\citep{gsreval2026}. For speech generation, the balance among naturalness, controllability, and responsiveness depends on application requirements. Evaluation criteria should reflect these task-specific priorities.
\FloatBarrier

\clearpage
\begingroup
\setlength{\parskip}{10pt}
\setlength{\baselineskip}{13pt}
\section{Boundaries and Future Work}\label{sec:boundaries-and-future-work}

\textbf{Data and Coverage.} Large-scale data production does not eliminate distributional biases or annotation errors. Further efforts will focus on annotation accuracy, speaker linking, speech boundary calibration, and reliable supervision of rare speech events. Targeted human review and downstream task validation will complement automated data curation.

\textbf{Recognition and Interaction.} Mixed Mandarin--dialect speech, overlapping speakers, and challenging acoustic environments remain important targets for improving recognition robustness. Further research will address contextual understanding, effective use of paralinguistic cues, faithful reformulation, and conversational turn-taking.

\textbf{Speech Generation.} Compositional generalization remains a challenge when speaker identity, dialect, emotion, prosody, and paralinguistic behavior must be controlled jointly. Research will focus on more effective attribute representations and context-aware expression, with systematic evaluation of controllability, pronunciation accuracy, speaker consistency, and naturalness.

\textbf{Evaluation and Optimization.} Broader benchmark coverage and better-calibrated evaluators are needed to assess increasingly subtle differences in speech capabilities. Fine-grained preference assessment, such as TTSJudge~\citep{real2026}, provides a basis for exploring data selection, preference learning~\citep{dpo2023}, and reward-guided model optimization, with human judgments serving as an important reference for evaluation.

\textbf{System Efficiency.} Further engineering efforts will address data processing throughput, streaming inference latency, computational efficiency, and system reliability. Evaluation under realistic operating conditions will complement offline benchmarks.

\section{Conclusion}\label{sec:conclusion}

By opening components at multiple stages of speech technology development, Xing-Audio enables researchers and developers to build upon individual resources and capabilities without having to adopt an entire system. We aim to make speech research more accessible and reproducible, broaden its coverage of linguistically diverse speech, and support the development of speech intelligence suited to real-world applications.

\section{Contributions and Acknowledgments}

All authors of Xing-Audio Technical Report are listed in alphabetical order by last name.

Authors: Yidan Cao, Hongjie Chen, Xiaomin Chen, Yu Chen, Mengjie Du, Wenxin Duo, Gao Gao, Fei Hao, Jiaxu He, Zhongjiang He, Qihan Hu, Jian Kang, Kelan Kuang, Jie Li, Yongxiang Li, Jie Lian, Boqing Liu, Gang Liu, Miao Liu, Yi Liu, Hang Lv, Bing Ma, Changhao Shan, Yaodong Song, Chao Wang, JinYang Wang, Qing Wang, Yiding Wang, Yuqian Wang, Guangmin Xia, Guanghui Xu, Pengyu Xu, Xiaopeng Xue, Xusheng Yang, Yan Yang, Yanbing Yang, Ailian Yao, Hui Zhang, Yuxin Zhang, Genliang Zhao, Jing Zhou, Yiming Zhou, Xuechao Zhu.

\par
\endgroup

\setlength{\textfloatsep}{20pt plus 2pt minus 4pt}
\setlength{\floatsep}{12pt plus 2pt minus 2pt}
\setlength{\intextsep}{12pt plus 2pt minus 2pt}
\clearpage
\phantomsection
\addcontentsline{toc}{section}{References}
\begingroup
\addfontfeatures{Ligatures=TeX}
\setlength{\bibsep}{6pt plus 1pt minus 2pt}
\bibliographystyle{xingaudio}
\bibliography{references}
\endgroup

\clearpage
\appendix

\raggedbottom

\setcounter{table}{0}

\renewcommand{\thetable}{A\arabic{table}}

\renewcommand{\theHtable}{appendix.\arabic{table}}

\phantomsection

\addcontentsline{toc}{section}{Appendix}

\section*{Appendix}

\begingroup
\small
\setlength{\tabcolsep}{3.5pt}
\setlength{\ReportTableWidth}{\dimexpr\linewidth-2\tabcolsep\relax}
\renewcommand{\arraystretch}{1.16}
\begin{longtable}{@{}L{0.300000\ReportTableWidth}L{0.700000\ReportTableWidth}@{}}
\caption{Models and tools used in the data pipeline.}\label{tab:a1} \\
\toprule
Tools and Models & URL \\
\midrule
\endfirsthead
\toprule
Tools and Models & URL \\
\midrule
\endhead
\bottomrule
\endfoot
\endlastfoot
FireRedASR2S & \url{https://github.com/FireRedTeam/FireRedASR2S} \\
Qwen3-ASR-1.7B & \url{https://github.com/QwenLM/Qwen3-ASR} \\
canary-qwen-2.5b & \url{https://huggingface.co/nvidia/canary-qwen-2.5b} \\
torchaudio.pipelines.MMS\_\allowbreak{}FA & \url{https://github.com/pytorch/audio} \\
DNSMOS & \url{https://github.com/microsoft/DNS-Challenge/tree/master/DNSMOS} \\
DeepFilterNet & \url{https://github.com/Rikorose/DeepFilterNet} \\
htdemucs & \url{https://github.com/adefossez/demucs} \\
Silero VAD & \url{https://github.com/snakers4/silero-vad} \\
MOSS-Transcribe-Diarize 0.9B & \url{https://github.com/OpenMOSS/MOSS-Transcribe-Diarize} \\
voxblink2\_\allowbreak{}samresnet100\_\allowbreak{}ft & \url{https://github.com/wenet-e2e/wespeaker} \\
Xing-Audio-DialectASR & \url{https://huggingface.co/XingChen-AGI/Xing-Audio-DialectASR} \\
Xing-Audio-NVVASR & \url{https://huggingface.co/XingChen-AGI/Xing-Audio-NVVASR} \\
\bottomrule
\end{longtable}
\endgroup

\begin{table}[H]
\centering
\caption{Speech duration by dialect region.}\label{tab:a2}
\small
\setlength{\tabcolsep}{3.5pt}
\setlength{\ReportTableWidth}{\dimexpr\linewidth-6\tabcolsep\relax}
\renewcommand{\arraystretch}{1.16}
\begin{tabular}{@{}L{0.3200000\ReportTableWidth}C{0.1800000\ReportTableWidth}L{0.3200000\ReportTableWidth}C{0.1800000\ReportTableWidth}@{}}
\toprule
Dialect group & Duration (h) & Dialect group & Duration (h) \\
\midrule
Yue & 203,633 & Zhongyuan (Central Plains) & 2,107 \\
Mandarin & 111,294 & Xiang & 499 \\
Xinan (Southwestern) & 66,637 & Xibei (Northwestern) & 480 \\
WU & 13,067 & JIN & 401 \\
MIN & 6,481 & GAN & 16 \\
Kejia (Hakka) & 6,651 & Others & 53,923 \\
\bottomrule
\end{tabular}
\end{table}

\begin{table}[H]
\centering
\caption{Domain distribution of the Mandarin dataset.}\label{tab:a3}
\small
\setlength{\tabcolsep}{3.5pt}
\setlength{\ReportTableWidth}{\dimexpr\linewidth-6\tabcolsep\relax}
\renewcommand{\arraystretch}{1.16}
\begin{tabular}{@{}L{0.3200000\ReportTableWidth}C{0.180000\ReportTableWidth}L{0.320000\ReportTableWidth}C{0.180000\ReportTableWidth}@{}}
\toprule
Domain & Duration (h) & Domain & Duration (h) \\
\midrule
Audiobook & 167,267 & Speech & 5,934 \\
News broadcast & 146,268 & Crosstalk & 5,118 \\
Interview & 34,540 & Daily dialogue & 4,069 \\
Teaching & 25,730 & Others & {24,615} \\
Film drama & 25,009 &  &  \\
Commentary & 21,648 &  &  \\
Podcast & 17,678 &  &  \\
\bottomrule
\end{tabular}
\end{table}

\begin{table}[H]
\centering
\caption{Speaker attribute distribution of the Mandarin dataset.}\label{tab:a4}
\small
\setlength{\tabcolsep}{3.5pt}
\setlength{\ReportTableWidth}{\dimexpr\linewidth-4\tabcolsep\relax}
\renewcommand{\arraystretch}{1.16}
\begin{tabular}{@{}L{0.300000\ReportTableWidth}L{0.400000\ReportTableWidth}C{0.3000000\ReportTableWidth}@{}}
\toprule
Attribute & Category & Percentage \\
\midrule
\multirow{3}{=}{Gender} & Female & 47.74\% \\
 & Male & 51.78\% \\
 & Uncertain & 0.48\% \\
\multirow{6}{=}{Age Group} & Young Adult & 63.23\% \\
 & Middle-Aged Adult & 27.94\% \\
 & Child & 4.54\% \\
 & Adolescent & 3.72\% \\
 & Older Adult & 0.09\% \\
 & Uncertain & 0.48\% \\
\bottomrule
\end{tabular}
\end{table}

\begin{table}[H]
\centering
\caption{Emotion label distribution of the Mandarin dataset.}\label{tab:a5}
\small
\setlength{\tabcolsep}{3.5pt}
\setlength{\ReportTableWidth}{\dimexpr\linewidth-4\tabcolsep\relax}
\renewcommand{\arraystretch}{1.53}
\begin{tabular}{@{}L{0.2800000\ReportTableWidth}C{0.3500000\ReportTableWidth}C{0.3700000\ReportTableWidth}@{}}
\toprule
Emotion Label & Share of Labeled Segments & Share of All Label Instances \\
\midrule
neutral & 78.88\% & 48.69\% \\
serious & 25.87\% & 15.97\% \\
confident & 10.49\% & 6.47\% \\
kind & 9.23\% & 5.70\% \\
happy & 6.11\% & 3.77\% \\
humorous & 5.51\% & 3.40\% \\
enthusiasm & 5.43\% & 3.35\% \\
anxious & 4.94\% & 3.05\% \\
polite & 4.63\% & 2.86\% \\
sad & 3.59\% & 2.21\% \\
angry & 2.17\% & 1.34\% \\
excited & 2.08\% & 1.28\% \\
surprised & 1.41\% & 0.87\% \\
disgusted & 0.41\% & 0.25\% \\
fearful & 0.37\% & 0.23\% \\
indifferent & 0.30\% & 0.19\% \\
satire & 0.30\% & 0.18\% \\
unknown & 0.27\% & 0.19\% \\
Total & 161.99\% & 100.00\% \\
\bottomrule
\end{tabular}
\end{table}

\begin{table}[H]
\centering
\caption{Audio segment duration distribution by language.}\label{tab:a6}
\small
\setlength{\tabcolsep}{3.5pt}
\setlength{\ReportTableWidth}{\dimexpr\linewidth-12\tabcolsep\relax}
\renewcommand{\arraystretch}{1.45}
\begin{tabular}{@{}L{0.1900000\ReportTableWidth}C{0.1350000\ReportTableWidth}C{0.1350000\ReportTableWidth}C{0.1350000\ReportTableWidth}C{0.1350000\ReportTableWidth}C{0.1350000\ReportTableWidth}C{0.1350000\ReportTableWidth}@{}}
\toprule
\multirow{2}{=}{Duration Range} & \multicolumn{3}{C{\dimexpr 0.4050000\ReportTableWidth+4\tabcolsep\relax}}{Share of Segments} & \multicolumn{3}{C{\dimexpr 0.4050000\ReportTableWidth+4\tabcolsep\relax}@{}}{Share of Duration} \\
\cmidrule(lr){2-4} \cmidrule(lr){5-7}
 & Chinese & English & Dialect & Chinese & English & Dialect \\
\midrule
< 5 s & 50.42\% & 50.57\% & 63.74\% & 13.09\% & 15.59\% & 27.89\% \\
5–10 s & 17.24\% & 19.56\% & 22.02\% & 13.97\% & 18.32\% & 30.34\% \\
10–15 s & 9.85\% & 12.32\% & 8.60\% & 13.59\% & 19.48\% & 20.29\% \\
15–20 s & 7.20\% & 9.31\% & 3.64\% & 14.03\% & 20.82\% & 12.28\% \\
20–25 s & 5.63\% & 5.73\% & 1.38\% & 14.41\% & 16.92\% & 5.93\% \\
25–30 s & 8.75\% & 2.29\% & 0.62\% & 27.27\% & 7.77\% & 3.26\% \\
≥ 30 s & 0.91\% & 0.22\% & 0.00\% & 3.64\% & 1.10\% & 0.01\% \\
\bottomrule
\end{tabular}
\end{table}

\noindent\begin{minipage}{\linewidth}

\textbf{JSON Metadata Example}

\begin{Verbatim}
{
  "source_wav": "yueyu__youtube/00008/8bmRc_wdTiw",
  "source_wav_path": "wav/source_wav/youtube/00008/8bmRc_wdTiw.flac",
  "raw_audio_path": "wav/raw_audio/youtube/00008/8bmRc_wdTiw.m4a",
  "segments": [
    {
      "cut_wav": "yueyu__youtube/00008/8bmRc_wdTiw__0000",
      "speaker": [0],
      "start": 0.0,
      "end": 5.8,
      "start_silence": false,
      "start_silence_sec": 0.04,
      "end_silence": false,
      "end_silence_sec": 0.04,
      "fireredlid_res": { "lang": "zh yue" },
      "teleaiasr_res": {
        "text": "咁大概几十级嘅啫，一上到去呢，就系呢个以前嘅丽的呼声。",
        "language": "zh yue",
        "norm_text": "咁大概几十级嘅啫，一上到去呢，就系呢个以前嘅丽的呼声。",
        "punc_corrected_text": "咁大概几十级嘅啫，一上到去呢，就系呢个以前嘅，丽的呼声。",
        "speed": 0.188
      },
      "qwen3asr_res": {
        "text": "咁大概几十级嘅啫，一上到咧就系呢个以前嘅尼的呼星。",
        "language": null,
        "norm_text": "咁大概几十级嘅啫，一上到咧就系呢个以前嘅尼的呼星。",
        "punc_corrected_text": "咁大概几十级嘅啫，一上到咧就系呢个以前嘅，尼的呼星。",
        "speed": 0.196
      },
      "pesq_score": 3.038,
      "stoi_score": 0.997,
      "dnsmos_score": 3.070,
      "is_fullband": 1,
      "silence_list": [[1.472, 2.176], [4.608, 5.056]],
      "text_sim_score": 0.833,
      "si_sdr_score": 10.145,
      "demucs_snr_score": 13.392,
      "dfn_snr_score": 26.287
    }
  ]
}
\end{Verbatim}

\textbf{English rendering of the Cantonese example}\newline{}
"It's only about a few dozen steps. Once you get up there, that's where the old Rediffusion was."

\end{minipage}

\end{document}